\documentclass[11pt]{article}
\usepackage[letterpaper,margin=1.0in]{geometry}

\usepackage{amsmath, amssymb, amsthm}
\usepackage{booktabs}
\usepackage{tabularx}
\usepackage{xcolor}
\usepackage
{hyperref}
\usepackage{graphicx}
\definecolor{navy}{RGB}{30, 58, 95}

\newtheorem{theorem}{Theorem}[section]
\newtheorem{lemma}[theorem]{Lemma}
\newtheorem{proposition}[theorem]{Proposition}

\theoremstyle{definition}
\newtheorem{definition}[theorem]{Definition}
\theoremstyle{remark}
\newtheorem{remark}[theorem]{Remark}

\title{$(2+\epsilon)$-Competitive Fully-Dynamic Steiner Tree with Constant Worst-case Recourse}
\author{
Bibek Maharjan, Sushant Bhattarai, Gokarna Sharma\\
\small Kent State University\\
\small\texttt{\{bmaharj1,sbhatt23,gsharma2\}@kent.edu}
\and
Sandeep S. Kulkarni\\
\small Michigan State University\\
\small\texttt{sandeep@msu.edu}}
\date{} 

\begin{document}
\sloppy
\maketitle

\begin{abstract}
We study the fully-dynamic Steiner tree problem with \emph{worst-case edge recourse} in arbitrary finite metric spaces $(V, d)$.  
We resolve the main open problem of Gupta and Kumar (SODA 2014)---maintaining an $O(1)$-competitive Steiner tree under both terminal insertions and deletions with $O(1)$ worst-case edge edits per update---and push all three dynamic regimes  to the exact $(2+\varepsilon)$-competitive terminal-MST ceiling, while establishing formal structural barrier theorems and sublinear worst-case computation time bounds in the metric model. 
\begin{itemize}
    \item \textbf{Fully-Dynamic:} For every $0 < \varepsilon < 1$, we give a deterministic algorithm maintaining a $(2+\varepsilon)$-competitive tree using $O(\varepsilon^{-2}\ln(2/\varepsilon))$ worst-case edge edits per update, cutting Gupta--Kumar's $4$-competitive amortized bound in half in the worst-case recourse model. We also establish a finite strict-improving-swap frontier ($< 205.45$ at $5$ swaps / $\le 44$ edits, $< 42.14$ at $7$ swaps / $\le 60$ edits, $< 9.78$ at $18$ swaps / $\le 148$ edits, and $4+\varepsilon$ in the limit, matching a lower bound of $4$ for strict improving swaps; the $4$-swap ratio remains open).
    \item \textbf{Insertions-Only and Bursts:} We prove $(2+\varepsilon)$-competitiveness in exact $\lceil r(3+4/\varepsilon)\rceil = O(r/\varepsilon)$ worst-case swaps per batch of size $r$, matching both the terminal-only ratio ceiling ($2$) and the $\Omega(1/\varepsilon)$ amortized recourse lower bound for fixed $r$. For $1$ swap per arrival, we obtain ratios $< 7.035$ (singles) and $< 8.481$ (pairs), paired with a general deterministic $3$-edit lower bound of $3/2$ (even with arbitrary Steiner vertices), which we prove is exact on the branching-chain family. For bursty insertions, we prove tight tradeoffs $\Theta(1+\log(1+b/s))$ (bounded bursts), $\Theta(1+\log t)$ (sparse serial swaps, exponentially improving Gu--Gupta--Kumar's $2^{O(t)}$), $\Theta(\min\{m, 1+\log(1+k-m)\})$ (arbitrary bursts), and $\Omega(\min\{\alpha, m\})$ (directed graphs of asymmetry $\alpha$).
    \item \textbf{Deletions-Only and Bursts:} We prove $(2+\varepsilon)$-competitiveness in at most $60 + 32\lceil 8/\varepsilon\rceil = O(1/\varepsilon)$ worst-case edits per deletion (asymptotically tight in both ratio and recourse), and exact $4$-competitiveness in $2$ swaps ($\le 20$ edits). We refute every fixed-rank $r \ge 2$ one-slot List-of-Lengths rule regardless of tie-breaking. For repeated deletion bursts of size $\le b$ with $s$ swaps per burst, we break the natural $s \ge 2b$ threshold down to \textbf{$5s \ge 9b$ ($s \ge 1.8b$)}, achieving history-independent $16$-competitiveness in $4b + 8s$ edits (and prove $9/5$ is tight for degree-credited list accounting). For single bursts we prove $2(1 + b/(s+1))$ and $\Omega(1+\log(1+b/s))$; for $1 \le s < 9b/5$ we prove $4(1 + 4m(b+2s))^{1/(1+\alpha)}$ for $m$ repeated bursts, exact $\Theta(H+1)$ zero-swap cost, a unit-line $\Omega_{b,s}(\log m)$ refutation of uniform list lengths, and a refutation of post-erasure survival trees.
    \item \textbf{Structural Barriers:} Under base-$2$ accounting, empty-node elimination hits an $\Omega(\varepsilon^{-2}/\log(1/\varepsilon))$ barrier for single-edge redirection with arbitrary degree penalties and an exponential $k = 2^{\Omega(1/\varepsilon)}$ block-budget barrier for connected full-block elimination (even ignoring subdivisions). For $1$-swap deletions, all four natural adaptive/physical scores ($\max S$, $\max D$, $\max(S-F)$, $\max(D-F)$, plus longest-first $D > KF$) have unbounded competitive ratio, direct $1$-swap Gupta--Kumar deactivation fails, and $s=4$ swaps in the fully-dynamic regime is ruled out under our low-level certificate. Finally, in the 
    strictly terminal-only, $V(T)=A$, bounded-degree paradigm, all fixed $k$-exchanges on tours ($\Delta=2$) fail with unbounded ratio, and longest-first feasible swaps at $\Delta=3$ fall to a reachable multiscale starvation lower bound for every fixed $s \ge 2$.
    \item \textbf{Computation Time and Space in Metric Spaces:} For $n = |V|$, we first show that Algorithms~1--7 as written run in deterministic worst-case $O(\varepsilon^{-2}\ln(2/\varepsilon)\,n^2)$ to $O(n^2)$ time per update/burst using $O(n)$ auxiliary space ($O(n^2)$ total space with an explicit distance matrix). We then upgrade these bounds to \emph{sublinear worst-case update time} against an adaptive adversary, parameterized modularly by the per-edge time $t = t_{\mathrm{MSF}}$ of any comparison-based dynamic MSF oracle ($t = \widetilde{O}(1)$ amortized~\cite{HdLT01} or randomized adaptive worst-case~\cite{MPGY26}; $t = n^{o(1)}$ strictly deterministic worst-case~\cite{CGLNPS20,NSW17}): we achieve $(2+\varepsilon)$ in $\widetilde{O}(t\sqrt{n}/\varepsilon + E)$ worst-case time and strict $O(n^2)$ space for both fully-dynamic ($O(\varepsilon^{-2}\ln(2/\varepsilon))$ edits) and insertions-only ($\lceil 1 + 12/\varepsilon\rceil$ swaps), and bring all bursty insertion and deletion regimes into $\widetilde{O}_k(r t n^{1/k})$ worst-case burst time and $\widetilde{O}_k(t n^{1+1/k})$ auxiliary space for any fixed $k \ge 2$.
\end{itemize}
\end{abstract}



\section{Introduction}

The \emph{Steiner tree} problem is a cornerstone of combinatorial optimization and network design, with applications ranging from VLSI routing and multicast communication to computational biology. Given a finite metric space $(V, d)$ and a subset of active \emph{terminals} $A \subseteq V$, the goal is to find a minimum-weight tree spanning $A$ that may optionally include inactive \emph{Steiner} vertices from $V \setminus A$. Even in the offline setting, the problem is NP-hard; 
while specialized offline algorithms achieve ratios below $1.39$~\cite{BGRS10}, any algorithm that connects terminals using metric shortest paths between terminals alone---without access to an offline Steiner oracle---is bounded by the classical minimum spanning tree (MST) heuristic~\cite{KMB81,TM80}, which achieves a tight factor of $2$ against $\operatorname{OPT}(A)$.

In modern dynamic networks, the terminal set $A$ is rarely static: nodes join and leave over time, either one by one or in \emph{bursts}. In the 
\emph{dynamic} Steiner tree problems, an algorithm must maintain a valid spanning tree $R$ of the current live terminals $A$ after every update (terminal insertions and deletions) while keeping its weight $w(R)$ competitive with $\operatorname{OPT}(A)$. Imase and Waxman~\cite{IW91} showed that if edges are irrevocable (zero recourse), no deterministic dynamic algorithm can beat a competitive ratio of $\Theta(\log |A|)$, even under terminal insertions alone. To overcome this logarithmic barrier,  
one allows \emph{edge recourse}---the number of edge additions and removals used to transform the previous tree into the new one.

A long line of work has explored the recourse-versus-ratio tradeoff. 
Imase and Waxman~\cite{IW91} initiated the recourse model with an $O(1)$-competitive algorithm using $O(n^{3/2})$ total edge changes over $n$ updates. For insertions-only, Megow, Skutella, Verschae, and Wiese~\cite{MSVW12} proved that $(2+\varepsilon)$-competitiveness, $0<\epsilon<1$, is achievable in $O(1/\varepsilon)$ \emph{amortized} swaps (with a matching $\Omega(1/\varepsilon)$ lower bound), and Gu, Gupta, and Kumar (GGK)~\cite{GGK16} de-amortized insertions-only recourse to $1$ \emph{worst-case} swap per arrival ($O(1)$-competitive) as well as a $2^{O(t)}$ bound for $1$ swap every $t$ arrivals. Incorporating terminal deletions proved substantially harder: Gupta and Kumar~\cite{GK14} gave an $O(1)$-competitive deletions-only algorithm with $O(1)$ worst-case edits, and a $4$-competitive \emph{fully-dynamic} algorithm (handling both insertions and deletions) with $O(1)$ \emph{amortized} edits---explicitly leaving open whether $O(1)$-competitiveness can be maintained in the fully-dynamic model with $O(1)$ \emph{worst-case} edge edits per update. Meanwhile, in the \emph{bursty} setting~\cite{SB17}, where terminals arrive or depart in batches of size $\leq b$, the recourse-versus-ratio tradeoffs remained largely uncharacterized.

This paper resolves Gupta and Kumar's fully-dynamic worst-case open problem affirmatively, cuts their $4$-competitive amortized bound in half to $(2+\varepsilon)$ in the worst-case recourse model, and pushes all three dynamic regimes---Fully-Dynamic, 
Insertions-Only and Bursts, 
and Deletions-Only and Bursts 
---to the exact $(2+\varepsilon)$-competitive terminal-MST ceiling without access to an offline Steiner oracle. Alongside these upper and lower bounds, we establish a suite of structural barrier theorems (Section~\ref{sec:barriers}) explaining why natural local potential rules and 
strictly terminal-only trees stall at our current recourse thresholds, and provide a complete computation-time and space complexity analysis in the finite metric-space model (Section~\ref{sec:time-space}) upgrading every regime from polynomial baseline time to sublinear worst-case update time.

\vspace{2mm}
\noindent{\bf Our Contributions.}
Table~\ref{tab:master} summarizes all proved upper bounds, lower bounds, and tightness results across all three regimes. 
The first result achieves $(2+\varepsilon)$-competitiveness in $O(\varepsilon^{-2}\ln(2/\varepsilon))$ worst-case edits per fully-dynamic update and charts the finite strict-improving-swap frontier starting at $s = 5$ swaps ($\le 44$ edits). The second result achieves tight $(2+\varepsilon)$ in $\lceil r(3+4/\varepsilon)\rceil$ swaps for Insertions-Only regime, tightens the $1$-swap constants alongside an exact $3/2$ general $3$-edit lower bound, and establishes tight $\Theta(1+\log(1+b/s))$ bursty and $\Theta(1+\log t)$ sparse-serial tradeoffs. The third result achieves tight $(2+\varepsilon)$ in $O(1/\varepsilon)$ edits and exact $4$ in $2$ swaps for Deletions-Only regime, breaks the repeated deletion-burst threshold down to $5s \ge 9b$ (ratio $16$), and gives sublinear-in-$m$ bounds for $1 \le s < 9b/5$. Finally, Section~\ref{sec:time-space} establishes the exact computation time and space complexity of all algorithms in $(V, d)$ (Table~\ref{tab:time-space}): starting from a baseline $O_\varepsilon(n^2)$ worst-case time and $O(n)$ auxiliary space analysis (§\ref{sec:baseline-poly}), we upgrade the fully-dynamic and insertions-only $(2+\varepsilon)$ algorithms to $\widetilde{O}(t\sqrt{n}/\varepsilon + E)$ worst-case update time in strict $O(n^2)$ space, and upgrade all bursty insertion and deletion regimes to $\widetilde{O}_k(r t n^{1/k})$ worst-case burst time and $\widetilde{O}_k(t n^{1+1/k})$ auxiliary space (§\ref{sec:sublinear-metric}).

\begin{table}[h]
\centering
\footnotesize
\begin{tabularx}{\textwidth}{@{}>{\raggedright\arraybackslash}p{0.15\textwidth} >{\raggedright\arraybackslash}p{0.25\textwidth} >{\raggedright\arraybackslash}p{0.22\textwidth} >{\raggedright\arraybackslash}X@{}}
\toprule
\textbf{Regime} & \textbf{Competitive Ratio} & \textbf{Worst-Case Recourse} & \textbf{Lower Bound / Tightness} \\
\midrule
Fully-Dynamic & $2+\varepsilon$ & $O(\varepsilon^{-2}\ln(2/\varepsilon))$ edits & Tight ratio ($2$); beats $4$ amort.; $\Omega(\varepsilon^{-2}/\log(1/\varepsilon))$ \& $2^{\Omega(1/\varepsilon)}$ barriers \\
Strict Improving & $<205.45$ / $<42.14$ / $<9.78$ & $5$ / $7$ / $18$ swaps \newline ($\le 44$ / $60$ / $148$ edits) & $(4+\varepsilon)$ limit; tight LB $4$; $s=4$ cert.\ refuted ($s=4$ open) \\
\toprule
Insertions Limit & $2+\varepsilon$ & $\lceil r(3+4/\varepsilon)\rceil$ swaps & Tight $\Theta(1/\varepsilon)$ for fixed $r$ \\
$1$-Swap & $<7.035$ (singles), $<8.481$ (pairs) & $1$ swap ($3$ / $4$ edits) & $3/2$ general $3$-edit LB; $>2.246$ Primal Core LB \\
Bounded Bursts & $\Theta(1+\log(1+b/s))$ & $s \ge 1$ swaps/burst & Matching $\Omega(1+\log(1+b/s))$ LB \\
Sparse Serial & $\Theta(1+\log t)$ & $1$ swap per $t$ arrivals & Exp.\ improves GGK's $2^{O(t)}$ \\
Arbitrary / Dir. & $\Theta(\min\{m, 1+\log(1+k-m)\})$ & Fixed $s \ge 1$ swaps/burst & Directed $\Omega(\min\{\alpha, m\})$ \\
\toprule
Deletions Limit & $2+\varepsilon$ & $\le 60+32\lceil 8/\varepsilon\rceil$ edits & Tight $\Theta(1/\varepsilon)$ ratio \& recourse \\
$2$-Swap Del. & Exact $4$ & $2$ swaps ($\le 20$ edits) & Fixed-rank $r\ge 2$ \& adaptive $1$-swap rules refuted \\
Dense Bursts & $16$ (history-independent) & $5s \ge 9b$ ($4b+8s$ edits) & Improves $s\ge 2b$; $9/5$ tight for deg-$3$ accounting \\
Sparse Bursts & $4(1+4m(b+2s))^{1/(1+\alpha)}$ \newline Single burst: $\le 2(1+\frac{b}{s+1})$ & $1 \le s < 9b/5$ swaps/burst & $\Omega(1+\log(1+b/s))$ LB; $\Omega_{b,s}(\log m)$ list LB; $\Theta(H+1)$ $0$-swap \\
\bottomrule
\end{tabularx}
\caption{A summary of established upper bounds,  lower bounds (LB), and tightness results.} 
\label{tab:master}
\end{table}

\vspace{2mm}
\noindent{\bf Overview of Techniques.}
Prior work on dynamic Steiner trees relied on two rigid paradigms: \emph{global amortized potentials} (such as the product-of-lengths potential in~\cite{GGK16,GK14,MSVW12}), which cannot bound worst-case recourse per step, and \emph{discrete exponential primal-dual hierarchies} (virtual ranks in~\cite{GGK16} and multi-level fake-moat deactivation in~\cite{GK14}), which lose large constant factors and 
break when insertions and deletions are mixed. Our techniques depart from both paradigms in six ways:

\begin{itemize}
    \item {\bf Continuous Suffix-Boundary Accounting. 
    }
    Rather than maintaining discrete primal-dual hierarchies, virtual ranks, or global amortized credit, we fix every continuous scale $x > 0$ and anchor the analysis at the last slot scoring below $x$ (the \emph{suffix boundary}). Every subsequent slot scores $\ge x$ and forces a guaranteed potential drop, directly cancelling suffix updates; integrating heavy-edge counts over $x > 0$ yields tight worst-case bounds uniformly across insertions, deletions, and fully-dynamic updates.

    \item \textbf{Breaking the Ratio-$4$ Wall in Fully-Dynamic Trees.} 
    All prior fully-dynamic algorithms~\cite{GK14,IW91} used strictly improving swaps plus immediate Extension Lock, which we prove hits a hard barrier at ratio $4$ (Theorem~\ref{thm:part1-frontier}). Breaking $4 \to 2+\varepsilon$ in worst-case recourse introduces three mechanisms absent from prior work: (i)~retaining dead degree-$2$ vertices as abstract subdivisions with explicit compression slots; (ii)~non-improving \emph{redirection} off low-degree ($\le k$) empty quotient nodes, rewarded by a degree penalty $\lambda D_x(T)$; and (iii)~a one-shot Kruskal output correction on a copy above cutoff $B = uW/2$, whose weight cancels the clipped tour integral $J(1)$ to give $(2+\varepsilon)\,\operatorname{OPT}$.

    \item \textbf{Tour Charging and Delayed Representatives. 
    }
    While~\cite{GGK16,MSVW12} achieved $(2+\varepsilon)$ only in $O(1/\varepsilon)$ \emph{amortized} swaps and~\cite{GGK16}'s virtual-rank coarsening degraded exponentially to $2^{O(t)}$ for $1$ swap per $t$ insertion arrivals, our edge-disjoint tour charging across scales $K^j x$ lifts tight $(2+\varepsilon)$ in $\lceil r(3+4/\varepsilon)\rceil$ swaps to \emph{worst-case} recourse. For sparse and bursty insertion arrivals (extending~\cite{SB17} to bounded recourse), \emph{Delayed Representatives} replaces rank-coarsening with a global max-priority queue and a threefold arc-packing decay (\emph{Clipped Attachment}, Lemma \ref{lem:clipped-attachment}), exponentially improving $2^{O(t)}$ to the tight $\Theta(1+\log t)$ and $\Theta(1+\log(1+b/s))$.

    \item \textbf{List-of-Lengths, Degree Credit, and $(1+\alpha)$-Moments.} 
    Instead of~\cite{GK14}'s multi-level primal-dual zombie deactivation, concatenating original MST edge lengths during Extension Lock preserves a purely combinatorial \emph{path invariant}, yielding $(2+\varepsilon)$ in tight $O(1/\varepsilon)$ worst-case edits and exact ratio $4$ in $2$ swaps for deletions-only. For repeated deletion bursts of at most $b$ terminals with a worst-case budget of $s$ swaps per burst (unexplored in prior work), \emph{degree-$3$-credited} list accounting lowers the history-independent threshold from $s \ge 2b$ to $5s \ge 9b$ (ratio $16$). In the sparser regime $1 \le s < 9b/5$, a convex $(1+\alpha)$-moment potential $\sum(h^{1+\alpha}-1)$ (for a constant $\alpha > 0$, where $h$ counts heavy list entries per edge) bypasses the $\Omega_{b,s}(\log m)$ uniform list-length obstruction over $m$ bursts.

    \item \textbf{Structural Barrier Constructions (Section~\ref{sec:barriers}).}
    Going beyond the classical $\Omega(1/\varepsilon)$ amortized insertions-only MST bound~\cite{MSVW12}, we introduce targeted adversarial gadgets---single-edge redirection and multiscale binary-tree instances, comb-and-arm and cubic-tree deletion-slope obstructions, and high-girth Eulerian parity ($\Delta=2$), multiscale starvation ($\Delta=3$), and $\Delta$-star barriers for zero-zombie trees---pinpointing why local potential rules stall at $O(\varepsilon^{-2}\ln(2/\varepsilon))$, $s=5$, and $1$-swap deletions.

    \item \textbf{Sublinear Worst-Case Metric Implementation (Section~\ref{sec:time-space}).}
    After establishing baseline $O_\varepsilon(n^2)$ worst-case time via an MST cut-reduction lemma (§\ref{sec:baseline-poly}), we bring our recourse algorithms into sublinear worst-case update time while preserving constant worst-case recourse (§\ref{sec:sublinear-metric}). For fully-dynamic and insertions-only $(2+\varepsilon)$, we combine four rotating two-level metric certificates~\cite{GHMY26} and periodic MSF space-rebuilding with three new data structures---\emph{Joint Integral Repair}, a \emph{Local Redirection Top-Tree}, and an \emph{Asymmetric Euler-Tour Birth Index}---together with an \emph{Insertion Cap Lemma} to achieve $\widetilde{O}(t\sqrt{n}/\varepsilon + E)$ worst-case time in strict $O(n^2)$ space. For bursty insertions and deletions, an \emph{Exact Surrogate-Cut Lemma} over $k$-level metric radial lists~\cite{RTZ05} preserves all cut minima of a fixed surrogate key without requiring the triangle inequality, achieving $\widetilde{O}_k(r t n^{1/k})$ worst-case burst time and $\widetilde{O}_k(t n^{1+1/k})$ auxiliary space.
\end{itemize}

\vspace{2mm}
\noindent{\bf Related Work.} 


{\bf Offline Steiner Tree and the Terminal-MST Ceiling.}
The offline Steiner tree problem is NP-hard; 
the best known polynomial-time approximation ratio is $\ln 4 + \varepsilon < 1.39$ via iterative randomized rounding~\cite{BGRS10}. Without access to an offline Steiner oracle---that is, when an algorithm connects terminals using metric shortest paths between terminals alone---the classical minimum spanning tree heuristic of Kou, Markowsky, and Berman~\cite{KMB81} (and Takahashi and Matsuyama~\cite{TM80}) achieves a tight factor of $2$. This factor of $2$ is the natural competitive ceiling for all terminal-based dynamic algorithms, and all three regimes in our paper 
match it up to an additive $\varepsilon$.


{\bf Online Steiner Tree Without Recourse.}
Imase and Waxman~\cite{IW91} introduced the dynamic metric Steiner tree problem and proved that the greedy algorithm achieves a tight competitive ratio of $\Theta(\log k)$ on $k$ terminals in undirected graphs, showing that $O(1)$-competitiveness is impossible without recourse. Westbrook and Yan~\cite{WY95} established the corresponding linear $\Theta(k)$ bounds in directed graphs, and Berman and Coulston~\cite{BC97} extended online primal-dual techniques (building on the offline primal-dual framework of Agrawal, Klein, and Ravi~\cite{AKR95} and Goemans and Williamson~\cite{GW95}) to online Steiner forest.


{\bf Insertions-Only and Amortized Recourse.}
To bypass the $\Omega(\log k)$ barrier, Imase and Waxman~\cite{IW91} initiated the online recourse model and gave an $O(1)$-competitive algorithm making $O(n^{3/2})$ total edge changes over $n$ arrivals. Megow, Skutella, Verschae, and Wiese~\cite{MSVW12} proved that greedy $(1+\varepsilon)$-improving swaps maintain a $(1+\varepsilon)$-approximate MST---and hence a $(2+\varepsilon)$-competitive Steiner tree---using $O(1/\varepsilon)$ \emph{amortized} edge swaps per arrival, together with a matching $\Omega(1/\varepsilon)$ amortized lower bound. GGK~\cite{GGK16} de-amortized insertions-only recourse via a primal-dual virtual-rank framework, achieving $O(1)$-competitiveness with $1$ \emph{worst-case} swap per arrival, as well as a $2^{O(t)}$-competitive bound when performing $1$ swap every $t$ arrivals. Our Insertions-Only result pushes worst-case insertions-only recourse to the exact $(2+\varepsilon)$ ceiling in $\lceil r(3+4/\varepsilon)\rceil = O(r/\varepsilon)$ swaps per batch of size $r$, tightens the $1$-swap constants ($<7.035$ for singles, $<8.481$ for pairs) alongside an exact $3/2$ general $3$-edit lower bound, and exponentially improves the sparse-serial bound of~\cite{GGK16} from $2^{O(t)}$ to $\Theta(1+\log t)$.

{\bf Deletions-Only and Fully-Dynamic Recourse.}
Gupta and Kumar~\cite{GK14} studied Deletions-Only and Fully-Dynamic regimes. For the Deletions-Only regime, they gave an $O(1)$-competitive algorithm using $O(1)$ worst-case edge edits per deletion via hierarchical primal-dual deactivation of dead (``zombie'') clusters. For the Fully-Dynamic regime, they proved that maintaining a $2$-stable extension tree yields a $4$-competitive algorithm with $O(1)$ \emph{amortized} edits per update, explicitly leaving open whether $O(1)$-competitiveness can be maintained in the fully-dynamic model with $O(1)$ \emph{worst-case} edits. Our Fully-Dynamic result resolves this open problem affirmatively and halves their amortized ratio from $4$ to $(2+\varepsilon)$ in $O(\varepsilon^{-2}\ln(2/\varepsilon))$ worst-case edits, while our Deletions-Only result tightens deletions-only to $(2+\varepsilon)$ in $O(1/\varepsilon)$ edits and exact ratio $4$ in $2$ swaps ($\le 20$ edits).

{\bf Bursty and Learning-Augmented Online Steiner Trees.}
Sharma and Busch~\cite{SB17} 
introduced the \emph{Bursty Steiner Tree Problem} (BSTP) without recourse, where $k$ terminals arrive across $m<k$ bursts, proving tight $\Theta(\min\{\log k, m\})$ competitive bounds in undirected graphs and asymmetry-$\alpha$ bounds in directed graphs. Xu and Moseley~\cite{XM22} bypassed the $\Omega(\log k)$ no-recourse barrier in the learning-augmented model using predicted terminal sets, obtaining tight $O(\log \eta)$ (undirected) and $O(\eta + \log k)$ (directed) bounds in terms of the prediction error $\eta$. In contrast, our Insertions-Only and Deletions-Only regimes characterize the exact recourse-versus-ratio tradeoffs for bursty insertions and deletions  without predictions. Finally, our refutation of bounded $k$-exchange dynamic tours connects to the local-search literature on $k$-opt for metric TSP, where Chandra, Karloff, and Tovey~\cite{CKT99} established worst-case locality gaps for $k$-opt.

{\bf Sublinear Update Time and Dynamic MSF Oracles.}
In parallel with recourse-focused work, Giliberti, Hajiaghayi, Mahdavi, and Yang~\cite{GHMY26} recently introduced a deterministic two-level sparse certificate achieving $(2+\varepsilon)$-approximation in $\widetilde{O}(\sqrt{n}/\varepsilon)$ \emph{amortized} update time (with $O_\varepsilon(n^2)$ space and $O(\sqrt{n}/\varepsilon)$ amortized recourse). In Section~\ref{sec:sublinear-metric}, we adapt two-level metric certificates and $k$-level radial bunches~\cite{RTZ05} to upgrade our metric-space algorithms from polynomial time to sublinear \emph{worst-case} update time while preserving constant worst-case recourse, parameterized modularly by any comparison-based dynamic Minimum Spanning Forest (MSF) oracle~\cite{CGLNPS20,HdLT01,MPGY26,NSW17}.

\section{Model and Preliminaries}

Let $(V, d)$ be a finite metric space. At each step, the live terminal set $A \subseteq V$ is updated by inserting an absent terminal, deleting a present terminal, or processing a burst of at most $b$ updates. A deterministic online algorithm maintains a connected tree $R$ with $A \subseteq V(R) \subseteq V$; vertices in $V(R) \setminus A$ are \emph{dead} (or \emph{Steiner}) vertices. We compare $w(R) = \sum_{e \in E(R)} d(e)$ against $M = \operatorname{OPT}(A)$ and $W = w(\operatorname{MST}(A))$ to obtain the {\em competitive ratio}, which satisfy $M \le W \le w(P) \le 2M$ for any cyclic shortcut tour $P$ of $A$. 

\begin{definition}[{\bf Dynamic Regimes and Benchmarks}]
\label{def:fully-dynamic}
Starting from $A_0 = \emptyset$, an online adversary issues terminal insertions and deletions (or bursts of size $\le b$). An algorithm is \emph{$c$-competitive} if $w(R_t) \le c \cdot \operatorname{OPT}(A_t)$ at every step $t$, and has \emph{worst-case edge recourse} at most $r$ if $|E(R_{t-1}) \triangle E(R_t)| \le r$ per step. Restricting to insertions gives Insertions-Only regime; starting from an initial $A_0$ and restricting to deletions gives Deletions-Only regime. None of our algorithms use an \emph{offline Steiner oracle} (which queries $\operatorname{OPT}(A)$ using arbitrary vertices in $V \setminus A$); without one, $w(\operatorname{MST}(A)) \le 2\,\operatorname{OPT}(A)$ sets the \emph{terminal-MST ceiling} of $2$.
\end{definition}

\begin{definition}[{\bf Edits, Swaps, Extension Lock, and Recourse Conversion}]
\label{def:swaps-vs-edits}
A \emph{primitive edge edit} inserts or removes one metric edge in $R$. A \emph{swap} (exchange) removes one tree edge and adds one crossing edge. \emph{Extension Lock} keeps every dead vertex at degree $\ge 3$ by pruning dead leaves ($1$ edit) and suppressing dead degree-$2$ vertices via direct metric shortcuts ($3$ edits). Consequently, $s$ swaps per update (or burst of size $\le b$) translate to:
\begin{itemize}
    \item \emph{Terminal-only (Insertions-Only):} $1 + 2s$ edits per arrival ($3$ for singles, $4$ for pairs at $s=1$).
    \item \emph{Extension Lock (Fully-Dynamic and Deletions-Only):} $\le 4 + 8s$ edits per update ($\le 4b + 8s$ per burst), as each update adds $\le 4$ edits and each swap triggers at most two suppressions ($2 + 2 \cdot 3 = 8$).
    \item \emph{Abstract subdivisions (Algorithm~1):} $\le 22$ projected edits per slot (Lemma~\ref{lem:part1-proj}).
\end{itemize}
\end{definition}

\begin{definition}[{\bf Zombies, Zero-Zombie Trees, and Primal Core}]
\label{def:zero-zombie}
\label{def:primal-core}
A \emph{zombie} is a deleted terminal retained as an internal dead vertex of degree $\ge 3$~\cite{GK14} to avoid $\Omega(n)$ edge replacements upon deleting a high-degree node. A \emph{zero-zombie} algorithm instead maintains $V(R) = A$ at all times using bounded maximum degree $\Delta$ (so any deletion reconnects in $\le 2\Delta - 1$ edits). \emph{Primal Core} (threshold $K > 1$, budget $s \ge 1$) attaches each arrival to its nearest present vertex (applying Extension Lock on deletions in Part~I), then repeats $s$ times: replace a longest tree edge $D$ admitting a crossing pair at distance $F < D/K$ by a shortest such pair (score $D$, or pad with $0$).
\end{definition}

\begin{definition}[{\bf State, List-of-Lengths, and Barrier Terminology}] ~~~~~~~~~
\begin{itemize}
    \item \emph{Persistent tree and subdivisions:} The internal tree $T$ maintained across updates, distinct from the reported tree $R$ after temporary output corrections (Algorithms~1 and~4). In Algorithm~1, dead degree-$2$ vertices are retained internally as \emph{subdivisions} for exact length tracking and projected out in $R = \pi(T)$.
    \item \emph{One-slot List-of-Lengths rule:} A deletions-only rule  storing concatenated original MST edge lengths on suppressed edges and performing $s = 1$ cheapest-live-cut swap per deletion based on a list score.
    \item \emph{History independence and degree-credited accounting:} A repeated-burst ratio depending only on $b$ and $s$ (not the burst count $m$). \emph{Degree-credited accounting} (Algorithm~7) adds $+1$ score per empty degree-$3$ quotient endpoint of a heavy list, lowering the history-independent threshold from $s \ge 2b$ to $5s \ge 9b$.
    \item \emph{Multiscale starvation:} An adversarial schedule (Theorem~\ref{thm:bar-zerozombie}) that repeatedly injects higher-scale improving swaps to monopolize all $s$ slots per step, permanently starving lower-scale edges from repair.
\end{itemize}
\end{definition}

\begin{definition}[{\bf Strict improving swaps}]
Given a maintained spanning tree $T$ on a vertex set $V(T) \supseteq A$ (where $V(T)\setminus A$ consists of dead Steiner vertices), an \emph{edge swap} replaces a tree edge $e \in E(T)$ with a non-tree edge $f$ connecting the two connected components of $T \setminus \{e\}$, yielding a new spanning tree $T' = T - e + f$ (optionally followed by Extension Lock cleanup of dead vertices of degree $\le 2$). We call such a swap a \emph{strict improving swap} if it strictly reduces the edge weight, i.e., $d(f) < d(e)$ (and, for a fixed threshold $K > 1$, a \emph{$K$-improving swap} if $d(e) \ge K\,d(f)$).
\end{definition}

\section{Fully-Dynamic Steiner Trees}
\label{sec:part1}

Algorithm 1 details our approach for a fully-dynamic $(2+\varepsilon)$-competitive Steiner tree.
We set
$u = \varepsilon/1000$, $K = 1+u$, $k = \lceil 100/u\rceil$, $\lambda = u/10^4$, $\delta = \lambda u/(100\ln k) = u^2/(10^6\ln k)$, $p = \lceil 20\lambda/\delta\rceil$, $C = K^p$, $n = p + \lceil 6/u\rceil$ (analysis only), and $s = \lceil 100/\delta\rceil$. We fix total orders for all tie-breaking.


\vspace{2mm}
\noindent{\bf Why strict improving swaps stop at ratio $4$, and how we break $4 \to 2+\varepsilon$ in Algorithm 1.}
In any terminal-based tree without an offline Steiner oracle, comparing against a doubled Steiner tour $P$ ($w(P) \le 2M$) naturally incurs a factor of $2$. When deletions retain dead Steiner vertices of degree $\ge 3$, contracting edges shorter than a threshold $x$ leaves a quotient tree with $t_x$ occupied (terminal-bearing) nodes and $f$ empty (dead) nodes. Since every empty node has degree $\ge 3$, Euler's formula gives $f \le t_x - 2$, so the total number of heavy edges can be up to $2(t_x - 1)$---introducing a second factor of $2$ ($2 \times 2 = 4$). Indeed, Theorem~\ref{thm:part1-frontier} proves that $4$ is a hard lower bound for any algorithm restricted to strict improving swaps.

\vspace{2mm}
\noindent\fbox{\begin{minipage}{\dimexpr\textwidth-2\fboxsep-2\fboxrule\relax}
\textbf{Algorithm 1: Fully-Dynamic $(2+\varepsilon)$-Competitive Steiner Tree} 
\smallskip
\hrule
\smallskip
\footnotesize
\textbf{Persistent State:} Abstract tree $T$ on distinct points of $V$ containing $A$, with stored edge lengths $\ell_e \ge d(u, v)$. Dead degree-$2$ vertices (\emph{subdivisions}) are retained in $T$; \emph{pruning} removes dead leaves and isolated dead vertices. Maximal paths with only subdivisions in their interior are \emph{segments}; the projection $\pi(T)$ replaces each segment by the direct metric edge between its endpoints.
\begin{enumerate}
    \item \textbf{Update Event:}
    \begin{itemize}
        \item \emph{Insert $v$:} If $v \in V(T)$, mark $v$ live (reactivation). Else attach $v$ as a live leaf to a nearest point in $V(T)$ with stored length $d(v, \cdot)$ (or as a singleton if $T = \emptyset$).
        \item \emph{Delete $v$:} Unmark $v$ and prune dead leaves.
    \end{itemize}
    \item \textbf{Scored Slots (repeat exactly $s = \lceil 100/\delta\rceil$ times):} For any $z > 0$, let the quotient at $z$ contract all edges with $\ell_e < z$ (nodes are \emph{occupied} if they contain a live point, else \emph{empty}). Choose a maximum-score candidate among:
    \begin{itemize}
        \item \emph{Live exchange:} Cut edge $e$ of length $D$, link live pair across cut at distance $F < D/K$. Score: $D$.
        \item \emph{Arbitrary-pair exchange:} Cut edge $e$ of length $D$, link any two vertices of $T$ across cut at distance $F < D/C$ (may be the endpoints of $e$ itself, resetting $\ell_e$). Score: $D/C$.
        \item \emph{Redirection:} Orient edge $e = vw$ of length $D$. For largest $z \in (0, D]$ where the quotient node of $v$ at $z$ is empty of degree $\le k$, replace $vw$ by $rw$ where $r$ is live on the $v$-side and $d(r, w) \le k^6 D$. Score: $z$.
        \item \emph{Compression:} Take a path of $\ge 2$ edges with only subdivisions in its interior, sum $S$, max edge $H$. Replace by one edge of stored length $S$. Score: $S/16$ if $H \le S/16$; or $z$ (largest feasible, i.e., smaller end length) if both end edges are $\ge z$ and all other path edges sum to $\le 16z$.
    \end{itemize}
    Execute the winning candidate and prune (or pad with score $0$ if none exists).
    \item \textbf{Kruskal Output Correction (on a copy of $T$, leaving $T$ unchanged):}
    \begin{itemize}
        \item If $|A| \le 1$, report the edgeless tree. Otherwise compute $W = w(\operatorname{MST}(A))$ and set $B = uW/2$.
        \item Contract edges of $T$ lighter than $B$; retain internal light trees of occupied nodes; discard empty nodes and all heavy edges ($\ge B$).
        \item Scan all live pairs in non-decreasing distance, adding a pair whenever it joins distinct components. Prune and project the resulting tree to output $R$.
    \end{itemize}
\end{enumerate}
\end{minipage}}
\medskip

To break ratio $4$ down to $2+\varepsilon$, we must eliminate small-degree empty nodes even when the replacement edge is longer than the removed edge. We do this via three mechanisms in Algorithm~1:
\begin{enumerate}
    \item \emph{Abstract subdivisions and compression:} Instead of immediately shortcutting degree-$2$ dead vertices in the persistent state, we keep them as subdivisions and only collapse long subdivision paths via explicit compression slots. This lets us track exact stored lengths while reporting the suppressed projection $\pi(T)$.
    \item \emph{Redirection:} Whenever an empty quotient node at scale $z$ has degree $\le k = \lceil 100/u\rceil$ (where $u = \varepsilon/1000$), we allow redirecting an incident edge $vw$ of length $D \ge z$ to a live vertex $r$ on the $v$-side within distance $k^6 D$. A potential penalty $\lambda D_x(T) = \lambda \sum_{v\text{ empty}} \min(k, \deg v)$ rewards this drop in empty degree by $\lambda$, offsetting the geometric-level increase of $\delta(1 + 6\log_K k)$.
    \item \emph{Kruskal output correction at cutoff $B = uW/2$:} The persistent tree $T$ is proved to have clipped weight $W_B = \sum_{e \in T_f} \min(B, \ell_e) \le J(1) + 10uM$, where $J(1) = \int_0^B N_P(x)\,dx$ is the clipped tour weight. On an output copy, replacing all $h < 6/u$ heavy edges above $B$ via Kruskal's algorithm adds at most $\int_B^\infty N_P(x)\,dx = w(P) - J(1)$. The two $J(1)$ terms cancel exactly, giving $w(R) \le w(P) + 10uM \le (2+\varepsilon)M$.
\end{enumerate}

\noindent{\bf Where does the $O(\varepsilon^{-2}\ln(2/\varepsilon))$ recourse exponent in Algorithm 1 come from?}
The slot budget is $s = \lceil 100/\delta\rceil$. Two inequalities govern $\delta$:
\begin{itemize}
\item [(i)] In redirection, the penalty saving $\lambda$ must dominate the geometric loss $\delta(1 + 6\log_K k) \approx \delta \cdot \frac{6\ln k}{u}$, forcing $\delta \approx \lambda u / \ln k$. 
\item [(ii)] In an arbitrary-pair exchange (score $D/C$, $C = K^p$), the cut edge is heavy on its scored range, so removing it splits no contracted node in the quotient tree $T_x$. Recall that the empty-node degree penalty is $D_x(T) = \sum_{v \text{ empty in } T_x} \min(k, \deg_{T_x}(v))$, which enters the scale-$x$ potential $\Phi_x(T)$ with weight $\lambda$ (i.e., as $\lambda D_x(T)$). Inserting the replacement edge increases the degree of each of its two endpoints in $T_x$ by at most $1$ (or merges two nodes without increasing the capped sum). Because the map $d \mapsto \min(k, d)$ is $1$-Lipschitz, meaning $|\min(k, d+1) - \min(k, d)| \le 1$, so a unit degree increase raises the capped degree by at most $1$ which increases $D_x(T)$ by at most $2$, costing at most $2\lambda$ in $\Phi_x(T)$.
\end{itemize}
Setting $p\delta \ge 20\lambda$ while keeping the low-level geometric error $n\delta \approx p\delta = O(u)$ allows $\lambda = u/10^4$. 
Substituting $\lambda = \Theta(u)$ into $\delta = \Theta(\lambda u / \ln k)$ yields $\delta = \Theta(u^2/\ln(1/u))$ and hence $s = O(\varepsilon^{-2}\ln(2/\varepsilon))$.

\subsection{Analysis of Algorithm 1} 

We prove the following theorem for Algorithm 1. 

\begin{theorem}[{\bf Fully-Dynamic $(2+\varepsilon)$-Competitiveness}]
\label{thm:part1-main}
For every $0 < \varepsilon < 1$, Algorithm~1 maintains a spanning tree $R$ of $A$ satisfying
\[
w(R) \le (2+\varepsilon)\operatorname{OPT}(A), \qquad |E(R_{\mathrm{old}}) \triangle E(R)| \le 40(s+1) = O(\varepsilon^{-2}\ln(2/\varepsilon))
\]
after every update. For mixed bursts of size $\le b$, serializing the updates achieves the same $(2+\varepsilon)$ bound in $40b(s+1)$ worst-case edits.
\end{theorem}

We first need to establish some lemmas that will be used in the proof of Theorem \ref{thm:part1-main}.

\begin{lemma}[{\bf Projection and Segment Accounting}]
\label{lem:part1-proj}
An update event or one slot changes $\pi(T)$ by at most $22$ edits and destroys at most $10$ old segment identities. Compression preserves $\pi(T)$ and all segment identities and sums.
\end{lemma}

\begin{proof}
Exposing a subdivision splits its projected edge at cost $3$. An exchange exposes up to four endpoints ($4 \times 3$), removes the old edge and adds the new link ($+2$), and triggers cleanup on each losing side: a dead degree-$3$ vertex dropping to degree $2$ needs one suppression ($+3$), and an exposed subdivision dropping to degree $1$ loses its remaining edge ($+1$) and can force at most one adjacent branch vertex suppression ($+3$), giving at most $12 + 2 + 2 \cdot 4 = 22$ edits. Redirection is an exchange; births, reactivations, and unmarkings cost strictly less. For segment identities, a cut destroys the segment containing it, at most $2$ segments split by gaining endpoints, and at most $3$ segments per losing side, totaling at most $9 \le 10$. Internal compression leaves endpoints and sums unchanged.
\end{proof}

Fix any finite update prefix ending with $|A| \ge 2$, and let $T_f, M, W, B$ denote the final abstract tree, $\operatorname{OPT}(A)$, $w(\operatorname{MST}(A))$, and $B = uW/2$. Doubling an optimum Steiner tree and shortcutting to $A$ yields a cyclic tour $P$ with $M \le W \le w(P) \le 2M$ and $uM/2 \le B \le uM$. For any tree or tour $Q$, let $N_Q(t)$ count edges of length $\ge t$. Define
\[
W_B = \int_0^B N_{T_f}(x)\,dx = \sum_{e \in T_f} \min(B, \ell_e), \qquad
J(c) = \int_0^B N_P(cx)\,dx = \sum_{e \in P} \min(B, \ell_e/c).
\]
For each $0 < x \le B$, start the scale-$x$ suffix immediately before the last slot of score below $x$ (including that boundary slot), or at the empty tree if none exists. Let $T_x$ be the starting tree, $L_x$ the number of update events in the suffix, and $m_x$ the number of slots scoring $\ge x$. Set $U = \int_0^B m_x\,dx$ and $I = \int_0^B L_x\,dx$, so $sI \le U$. Each event participates on $(0, a]$ where $a$ is the minimum of $B$ and all strictly later slot scores (its \emph{cap}). For a slot of score $\sigma$, set $b = \min(a, \sigma)$ and $e = a - b$. Then $\sum_{\mathrm{slots}} b = U$, $\sum_{\mathrm{slots}} e \le B$, $\sum_{\mathrm{slots}} a \le U + B$, and $\sum_{\mathrm{updates}} a = I$.

Define the potential on an abstract tree $T$ (zero on the empty tree) by
\[
\Phi_x(T) = N_T(x) + \lambda D_x(T) + \delta \sum_{j \ge 0} N_T(K^j x), \qquad
D_x(T) = \sum_{v\text{ empty at }x} \min(k, \deg v).
\]
One edge of length $t$ contributes $G_a(t) = \sum_{j \ge 0} \min(a, t/K^j) \le (K/u)t$ before multiplying by $\delta$. By our parameter choice, $K^{n-p} \ge e^3 > 16$, $100/u \le k \le 101/u$, $k\lambda \le 0.0101$, $\delta(1 + 6\log_K k) < \lambda/2$, $10\delta/u < \lambda/2$, $p\delta \ge 20\lambda$, $n\delta \le 21\lambda = 0.0021u$, and for $\eta = 256000/k^{11}$, $100\eta/\delta < 1/10$.

\begin{lemma}[{\bf Starting Tree: Occupied and Empty Nodes}]
\label{lem:part1-start}
For every $z \ge x$, let $t_z$ count occupied nodes of $T_x$ at $z$. Then $t_z - 1 \le N_P(z/K) + L_x$ and $N_{T_x}(z) \le 2(N_P(z/K) + L_x)$. Moreover, with $A_x = N_P(x/K) + L_x$, $F_x = N_P(kx/K) + L_x$, and $Q_x(T) = \sum_{\mathrm{segments } P'} \min\{1, (S(P')/x)^2\}$,
\[
N_{T_x}(x) \le \left(1 + \frac{4}{k-1}\right)A_x + F_x + \eta(Q_x(T_x) + 2N_{T_x}(x)), \qquad \int_0^B Q_x(T_x)\,dx \le 2W_B + 10(U + B + I).
\]
\end{lemma}

\begin{proof}
Live vertices in distinct nodes of $T_x$ at $z$ are separated by $\ge z/K$ (else a live exchange scores $\ge x$). Marking continuously live old vertices on $P$ with their starting node labels gives $t_z - 1 \le N_P(z/K) + L_x$. Every light run inside a segment has length $\le 16z$ (else compression scores $\ge z$), and every empty node has degree $\ge 3$ (degree $2$ would trigger the second compression test at $z$), so $f \le t_z - 2$ and $N_{T_x}(z) \le 2(t_z - 1)$.

For the refined bound at $x$, root the quotient at an occupied node ($t = t_x$). Nodes of degree $> k$ (exceptional) number $h \le 2(t-1)/(k-1)$. For an ordinary occupied child of an ordinary empty parent, if its parent edge exceeds $kx$, it stays separated at $kx$ (at most $t_{kx} - 1 \le F_x$ such children). Otherwise its port inside the child must be farther than $k^6 x / 2$ in stored path length from every live point in the child (else redirecting another child edge $D \ge x$ of the empty parent to that live point gives distance $$\le D + 16(k+1)x + kx + k^6 x/2 \le k^6 D,$$ scoring $\ge x$). Sending unit flow from the port split equally among branches leading to live points (with $\le k$ unary nonterminals) gives $\sum f_i^2 \le k + 2$ and $\sum f_i r_i > k^6 x / 2$; Cauchy--Schwarz yields $\sum (r_i/x)^2 \ge k^{11}/1000$. Summing over disjoint child interiors bounds these children by $\eta(Q_x(T_x) + 2N_{T_x}(x))$. Counting children of the $a$ ordinary empty parents gives $$a + h \le 2h + F_x + \eta(Q_x(T_x) + 2N_{T_x}(x));$$ adding $t - 1$ proves the first claim. Integrating surviving and destroyed segment identities via Lemma~\ref{lem:part1-proj} proves the integral bound.
\end{proof}

\noindent{\bf High geometric levels ($j \ge n$).}
Let $b_j(x)$ count suffix births attached at length $\ge K^j x$. For $j < n$, Lemma~\ref{lem:part1-start} gives $$\delta \sum_{j<n}(N_{T_x}(K^j x) + b_j(x)) \le 2n\delta N_P(x/K) + 3n\delta L_x.$$ For $j \ge n$, order abstract disappearances deterministically (sequential leaves for pruning; outward from one max edge $H$ for compression, assigning each removed vertex its outward edge $\ell$, so nearest-remaining distance $q \le \ell$). Set $z = K^j x$, $y = z/C = K^{j-p} x$. Label each starting node at $z$ and each birth in $b_j(x)$ (plus the free first vertex if starting empty). Original vertices in distinct nodes are separated by $\ge y$. Track the last-disappearing original member (preferring a survivor) of each starting label and each labelled birth: stop before a move $q \ge y/8$ (long stop, counted by $Z_j(x)$) or when total travel reaches $y/4$ (short stop). Unfinished tracks stay $\ge y/2$ apart, so each disappearance moves at most one track per level. Short stops after the first move visit only suffix births and sum to $\le (1 + 1/u)L_x$. Cutting final edges $\ge y/16$ and walking each component twice bounds unfinished labels minus $1$ by $$N_{T_f}(y/16) + \frac{8}{y}\sum_{\ell_e < y/16,\text{ birth-birth}} \ell_e.$$ Summing over $j \ge n$ (using $K^{n-p} > 16$) gives
\[
\delta \sum_{j \ge n} (N_{T_x}(K^j x) + b_j(x)) \le \delta \sum_{i \ge 0} N_{T_f}(K^i x) + \frac{4\delta}{u}L_x + \delta \sum_{j \ge n} Z_j(x).
\]
One disappearance of cap $a$ and assigned length $\ell$ incurs integrated long-stop charge $\sum_{j \ge n} \min(a, 8qK^{p-j}) \le \delta G_a(\ell)$, paid by the discarded edge's geometric saving.

\begin{lemma}[{\bf Integrated Slot Progress}]
\label{lem:part1-slot}
Every slot of score $\sigma$ and cap $a$ has net integrated saving (potential drop minus long-stop charges) at least $\delta b - (1 + 20k\lambda)e$, where $b = \min(a, \sigma)$ and $e = a - b$.
\end{lemma}

\begin{proof}
Cutting a heavy edge splits no node; cutting a light edge splits at most one node (costing $\le 2k\lambda$); adding a heavy edge adds $\le 2$ to $D_x$ ($1$-Lipschitz); adding a light edge merges nodes at zero penalty cost. Thus: (1) A live exchange ($x \le b$) cuts a heavy edge, touches only occupied nodes, and saves $\ge \delta$. (2) An arbitrary-pair exchange ($x \le b$) cuts a heavy edge (no split), so penalty rises by $\le 2\lambda$, while $F < D/K^p$ saves $p\delta$; hence $p\delta - 2\lambda \ge 18\lambda > \delta$. (3) A redirection ($x \le b$) saves $\ge \lambda$ in penalty on an empty refinement of degree $\le k$, while the $k^6$ length increase costs $\le \delta(1 + 6\log_K k) < \lambda/2$, leaving $> \delta$. (4) For compression, let $R_a = \sum_{\mathrm{edges} \ne H} \min(a, \ell)$; geometric loss is $\le (2\delta/u)R_a$ (and $\le (2\delta a/u)\ln(S/H)$). For two heavy ends ($S \le 18H$), an empty internal node disappears for $x \le b$, saving $\lambda - 2\delta\ln(18)/u > \lambda/2$ on $b$. For $S/16$, if $a \le 2\sigma = S/8$, then $R_a \ge 7a$, giving net saving $\ge 7(1 - 2\delta/u)a - (1 + 2k\lambda)a > 5a > \delta a$; if $a > 2\sigma$, then $e > a/2$, $R_a < 8a$, and loss $\le (16\delta/u + 2k\lambda)a \le 20k\lambda e - \delta b$.
\end{proof}

\begin{proof}[{\bf \em Proof of Theorem~\ref{thm:part1-main}}]
Write $J_0 = J(1/K)$ and $J_1 = J(k/K)$. Since $D_x(T_x) \le 2N_{T_x}(x)$, integrating Lemma~\ref{lem:part1-start} with $1 + 2\lambda$ on the starting tree, telescoping $\int_0^B \Phi_x(T_f)\,dx$, cancelling the final geometric sum, and applying Lemma~\ref{lem:part1-slot} and update cost $(1 + 2k\lambda)I$ yields
\[
W_B + \delta U \le (1 + 2\lambda)\left[\left(1 + \frac{4}{k-1}\right)J_0 + J_1\right] + 2n\delta J_0 + 5I + 2B + 100\eta(W_B + U + B + J_0).
\]
Using $I \le U/s$ and $5/s + 100\eta < \delta$, discard the $U$ remainder. Since $J_0 \le KJ(1)$, $2\lambda = 0.0002u$, $2n\delta \le 0.0042u$, and $100\eta < u/1000$, we obtain $$(1 - 100\eta)W_B \le (1 + 1.6u)J(1) + 0.021uM + (2 + 100\eta)B \le J(1) + 5.3uM,$$ proving $W_B \le J(1) + 10uM$.

For Kruskal correction, let $h = N_{T_f}(B)$. Removing $h$ heavy edges and adding $t - 1 \le h$ Kruskal links cannot increase counts at $x \le B$; for $x > B$, just before scanning distance $x$, the $c$ components require $c - 1 \le N_P(x)$ links. Integrating before projection gives $$w(R) \le W_B + \int_B^\infty N_P(x)\,dx \le J(1) + 10uM + w(P) - J(1) \le (2 + 10u)M < (2+\varepsilon)M.$$ Finally, $h \le W_B/B < 6/u$. Sequentially exchanging each Kruskal link for a remaining heavy edge on its cycle costs $\le 22h$ projected edits by Lemma~\ref{lem:part1-proj}. Undoing the old correction, updating, and re-applying correction costs at most $22(s + 1 + 12/u) \le 40(s+1) = O(\varepsilon^{-2}\ln(2/\varepsilon))$ edits.
\end{proof}

\subsection{Strict-Improving-Swap Finite Frontier and Ratio-4 Barrier}

\begin{theorem}[{\bf Strict-Improving Frontier and Lower Bound of $4$}]
\label{thm:part1-frontier}
Under Primal Core with Extension Lock (longest-first factor-$K$ exchanges, $4 + 8s$ edits per update):
\begin{enumerate}
    \item \emph{Finite Frontier:} ($s=5$, $\le 44$ edits) achieves $< 205.45$; ($s=7$, $\le 60$ edits) achieves $< 42.14$; ($s=18$, $\le 148$ edits) achieves $< 9.78$; and $(4+\varepsilon)$ is achieved in $O(\varepsilon^{-1}\ln(2/\varepsilon))$ swaps.
    \item \emph{Matching Lower Bound of $4$:} Any deterministic algorithm restricted to strict improving swaps has competitive ratio at least $4$.
\end{enumerate}
\end{theorem}

\begin{proof}
For (1), use the discrete geometric potential $\Phi_x(Q) = \sum_{j \ge 0} N_Q(K^j x)$ with low levels $0 \le j < n$ and high levels $j \ge n$, tracking last-disappearing originals and charging short disappearance moves ($q < \alpha y$) after the first move to suffix births (costing $R = 1 + \alpha/(\beta(K-1))$ per insertion). Long stops ($q \ge \alpha y$) are paid by cleanup concavity via $D = V/(2\alpha)$ where $V = K^{2-n}/(K-1)$. Mixing low gap tests at $y, y/2$ with weights $t_j$ gives $Ew + AU \le PM$ with $E = K/(K-1) - V/\rho - 2D$, $A = 1 - 2D - \max\{2n + D, 2n - \sum t_j + R + 2/h\}/s$, and $P = 4\sum_{j<n} K^{1-j}(1+t_j) + 2hK^{1-n}/(\beta(1-2/K))$, verified in exact rational arithmetic for $(s, n) \in \{(5, 2), (7, 3), (18, 8)\}$ and $s = 4n = O(\varepsilon^{-1}\ln(2/\varepsilon))$.

For (2), take an unrooted tree of internal degree $3$ with $p$ leaves, tree-edge distances $1$, all other tree-pair distances $1+\delta$, and an unused Steiner hub at distance $(1+\delta)/2$ from every vertex ($0 < \delta < 1$). Insert all tree vertices in connected order (forming the unique MST), then delete all internal vertices. Every dead vertex has degree $3$ (no cleanup) and every crossing edge has length $1+\delta > 1$ (no strict improving swap). The tree costs $2p-3$ while the hub star costs $p(1+\delta)/2$, giving ratio $(2p-3)/(p(1+\delta)/2) \to 4$ as $p \to \infty$, $\delta \to 0$.
\end{proof}

\begin{remark}[{\bf \em Why the Frontier Starts at $s = 5$ ($s = 4$ Is Open)}]
Under Theorem~\ref{thm:part1-frontier}, $s = 5$ swaps ($\le 44$ edits) is the exact threshold of our geometric-potential certificate. As proved in Theorem~\ref{thm:bar-1swap}(3), no parameter choice can make the slot-progress coefficient $A$ positive at $s = 4$ (even if insertions were free): for $n \ge 2$ low levels, the deletion slope alone forces $A \le 1 - 2D - (2n+D)/4 \le -9D/4 < 0$, while for $n = 1$ we have $D = K/[2\alpha(K-1)] > 1$. Whether a different algorithm or analysis achieves $O(1)$-competitiveness in $\le 4$ swaps remains open. 
\end{remark}

\begin{remark}[{\bf \em Extension of Fully-Dynamic to Fully-Dynamic Mixed Bursts}]
We discussed so far the single-update framework; for mixed bursts of up to $b$ insertions and deletions with $s$ swaps per burst, the behavior splits into two regimes:
\begin{enumerate}
    \item {\em Linear recourse ($s = \Omega(b)$):} Serializing the $b$ updates carries over every single-update bound with recourse scaled linearly by $b$. Algorithm~1 maintains $(2+\varepsilon)$-competitiveness in $O(b\,\varepsilon^{-2}\ln(2/\varepsilon))$ worst-case edits per burst (with a minor saving from running the Kruskal output correction once per burst rather than $b$ times). Similarly, Theorem~\ref{thm:part1-frontier} scales linearly to $< 205.45$ at $5b$ swaps ($\le 44b$ edits), $< 42.14$ at $7b$ swaps ($\le 60b$ edits), and $< 9.78$ at $18b$ swaps ($\le 148b$ edits), since each update costs $\le 4$ primitive edits and each swap costs $\le 8$ primitive edits under Extension Lock ($4b + 8s$ edits per burst). Linear-in-$b$ recourse is necessary for $O(1)$-competitiveness, as both the insertions-only (Theorem~\ref{thm:part2-bursts}) and deletions-only (Proposition~\ref{prop:part3-lb}) burst lower bounds already force $\Omega(1 + \log(1 + b/s))$.
    \item {\em Sparse recourse ($1 \le s < 5b$):} This regime is genuinely open and does not follow from our current techniques: the fully-dynamic suffix-boundary proof fails below $s = 5b$ because update charges outpace swap credit; Insertion-Only's Delayed Representatives (Section \ref{sec:part2}) breaks under deletions because $\operatorname{OPT}(A)$ can drop and strand pending subtrees; and Deletion-Only's List-of-Lengths (Section \ref{sec:part3}) relies on the MST path invariant, which insertions violate. Obtaining a history-independent bound (e.g., $O(1 + \log(1 + b/s))$) for sparse fully-dynamic bursts strictly subsumes both second  ($1 \le s \le 4$ at $b = 1$) and third  ($1 \le s < 9b/5$ for deletions-only bursts) open problems.
\end{enumerate}
\end{remark}

\section{Insertions-Only and Bursty Steiner Trees}
\label{sec:part2}
Algorithm 2 details our approach for an Insertions-Only primal core with batch size $r\geq 1$. 

\vspace{2mm}
\noindent\fbox{\begin{minipage}{\dimexpr\textwidth-2\fboxsep-2\fboxrule\relax}
\textbf{Algorithm 2: Insertions-Only Primal Core 
}
\smallskip
\hrule
\smallskip
\footnotesize
\textbf{Parameters:} Threshold $K > 1$ (set $K = 1+\varepsilon/2$ for $(2+\varepsilon)$), batch size $r \ge 1$, swap budget $s$ (set $s = \lceil r(3+4/\varepsilon)\rceil$ for $(2+\varepsilon)$, or $s = 1$ for single-swap mode).
\begin{enumerate}
    \item \textbf{Batch Attachment:} For each of the $\le r$ arriving terminals in the batch, attach it to its nearest already-present terminal (first terminal free).
    \item \textbf{Greedy Swaps (repeat $s$ times):} Choose a longest tree edge $D$ admitting a crossing pair of terminals at distance $F < D/K$. Replace $D$ by a shortest such crossing pair (score $D$), or pad with score $0$ if none exists.
\end{enumerate}
\end{minipage}}
\medskip

\vspace{2mm}
\noindent\textbf{Why $(2+\varepsilon)$ needs exact $O(r/\varepsilon)$ swaps:} In Primal Core with $K = 1+\varepsilon/2$, every swap saves at least $1$ in $\sum_{j \ge 0} N_T(K^j x)$. At level $z = K^j x$, any cyclic tour gap between unlike marks that lacks a long edge ($\ge z/K$) must contain an unmarked interior vertex---and because every old vertex is marked, every edge in that gap touches a suffix arrival. Summing $K\ell/z$ over levels $K^j x > K\ell$ charges each incident tour edge at most $K/(K-1)$. Since at most $2L$ tour edges touch $L$ arrivals, $s \ge r(1 + 2K/(K-1)) = r(3 + 4/\varepsilon)$ cancels the arrival term completely with no logarithmic loss.


\vspace{2mm}
\noindent\textbf{Why bursty insertions are tight at $\Theta(1 + \log(1+b/s))$:} With $s$ swaps per burst of size $b$, we only have $1$ swap per $q \approx b/s$ arrivals. Delayed Representatives (Algorithm~3) keeps a $1$-swap-per-promotion core and queues pending arrivals by attachment distance, promoting the globally largest pending key every $q$ arrivals. By a circular-arc packing argument (the Clipped Attachment, Lemma \ref{lem:clipped-attachment}), overlapping arcs decay by a factor of $3$, bounding total pending cost by $O(M(1+\log q)) = O(M(1+\log(1+b/s)))$. Conversely, gluing $N = 4(s+1)(d+1)$ Imase--Waxman diamonds \cite{IW91} of depth $d = \Theta(\log(b/s))$ forces $\Omega(d)$ even with $s$ swaps per burst.

\subsection{Analysis of Algorithm 2}
We prove the following theorem for Algorithm 2.

\begin{theorem}[{\bf Tight Insertions-Only $(2+\varepsilon)$-Competitiveness}]
\label{thm:part2-main}
For every $0 < \varepsilon < 1$ and batch size $r \ge 1$, Algorithm~2 with $K = 1+\varepsilon/2$ and $s = \lceil r(3+4/\varepsilon)\rceil = O(r/\varepsilon)$ worst-case swaps per batch maintains a $(2+\varepsilon)$-competitive terminal spanning tree.
\end{theorem}

\begin{proof}
Fix a final doubled and shortcut optimum tour $P$ with $|A| \ge 2$. At $x > 0$, start the suffix immediately before the last slot scoring below $x$ (or at initialization), and let $L$ count subsequent arrivals (including any free first vertex). At least $sL/r$ slots score $\ge x$, each saving at least $1$ in $\sum_{j \ge 0} N_T(K^j x)$ at the largest level reached by $D$; other swaps never increase it.

At $z = K^j x$, label the starting components formed by edges $< z$. Mark every old vertex with its component label, and mark each suffix arrival attached at length $\ge z$ with a fresh label (plus the free first vertex if starting empty). The label count minus $1$ equals the starting tail plus all attachment increments at $z$. Unlike marks are separated by $\ge z/K$ by boundary maximality and nearest attachment.

Reading consecutive marks cyclically on $P$, at least $(\text{label count} - 1)$ gaps have unlike endpoints. Charge a gap containing an edge $\ge z/K$ to that edge. Otherwise, the gap has length $\ge z/K$ and an unmarked interior vertex; since all old vertices are marked, every edge in the gap touches a suffix arrival. Charge $K\ell/z$ to each such edge of length $\ell$. Gaps at level $z$ are edge-disjoint, and across all levels one edge pays at most $\sum_{j: K^j x > K\ell} \frac{K\ell}{K^j x} \le \frac{K}{K-1}$. At most $2L$ tour occurrences qualify, so
\[
\sum_{j \ge 0} N_{T_f}(K^j x) \le \sum_{j \ge 0} N_P(K^{j-1}x) + L\left(1 + \frac{2K}{K-1} - \frac{s}{r}\right) \le \sum_{j \ge 0} N_P(K^{j-1}x).
\]
Integrating over all $x > 0$ and cancelling $\sum_{j \ge 0} K^{-j}$ gives $w(T_f) \le K w(P) \le (2+\varepsilon)M$.
\end{proof}

\subsection{Single-Swap Constants and Exact $3/2$ General Lower Bound}

For $s = 1$ swap per batch, using the piecewise gap kernel $g(t) = 1$ for $t \ge 1$ and $g(t) = \min\{1 - a, ((1+a)t - a)_+\}$ for $t < 1$ gives $w/M \le 2(K-1)\sum_{j \ge 0} K^{-j}[(1+a_j)\ln(1/a_j) + a_j]$ whenever $r\sum_j a_j \le 1$. 
This yields $< 7.034215$ for singles ($r = 1$, $K = 1.326555$, $3$ edits) and $< 8.480650$ for pairs ($r = 2$, $K = 1.289572$, $4$ edits). Inserting one point per arm of a unit star at distance $1/K$ from the center proves a $3 - 1/K > 2.246$ lower bound for Primal Core itself.

\begin{theorem}[{\bf General Deterministic $3$-Edit Lower Bound}]
\label{thm:part2-lb}
Every deterministic online algorithm for insertions-only metric Steiner tree making at most $3$ primitive edits per arrival (even allowing arbitrary Steiner vertices) has competitive ratio at least $3/2$. Moreover, $3/2$ is exact on the branching-chain instance family below.
\end{theorem}

\begin{figure}[t]
\centering
\includegraphics[width=\textwidth]{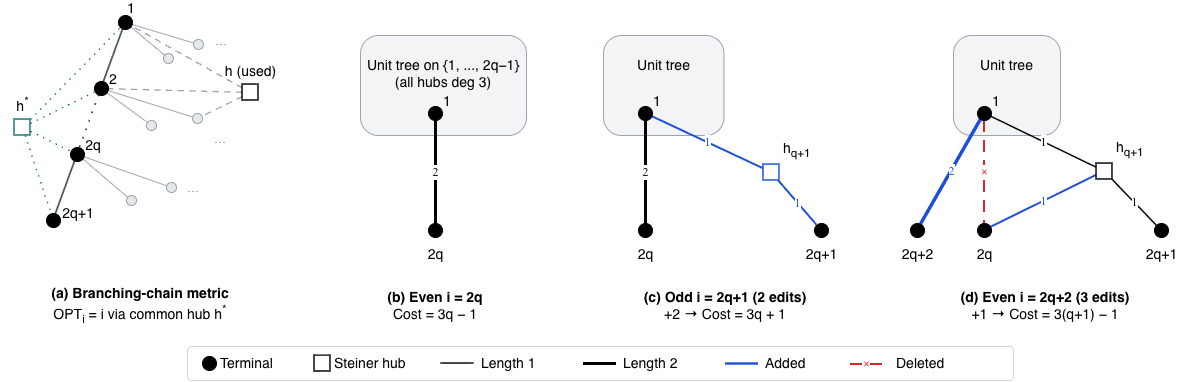}
\caption{Illustration of the exact $3/2$ deterministic $3$-edit lower bound in Theorem~\ref{thm:part2-lb}. \textbf{(a)}~The branching-chain metric: revealed terminals descend along a root-to-leaf path while avoiding every previously used hub $h$, whereas an unrevealed common hub $h^*$ connects all $i$ terminals at cost $\mathrm{OPT}_i = i$. \textbf{(b)--(d)}~The forced $2$-step inductive cycle under at most $3$ primitive edits per arrival: odd steps add a fresh two-spoke hub ($2$ edits, cost $+2$), and even steps delete the old length-$2$ edge, attach $2q$ to $h_{q+1}$ by a unit spoke, and attach $2q+2$ to $1$ by a new length-$2$ edge ($3$ edits, cost $+1$), driving the ratio $(3q-1)/(2q) \to 3/2$.}
\label{fig:3edit-lb}
\end{figure}

\begin{proof}
Take a rooted tree of arbitrary depth $D$ with branching factor $> 10D$. Include its nodes and one hub per root-to-leaf path, with distance $1$ between a hub and each node on its path, and distance $2$ between all other pairs. Reveal a descending chain from the root, choosing each next node outside all currently used hub paths (possible since a competitive tree uses $< 2D$ vertices). At prefix $i \ge 2$, $\operatorname{OPT}_i = i$ via a common hub
(see Figure~\ref{fig:3edit-lb} for an illustration of the branching-chain metric and the forced $2$-step inductive cycle.)


Assume every ratio is strictly below $3/2$. By induction on even $i = 2q$, the tree cost is forced to $3q - 1$, has no Steiner leaves, has all hubs of degree $3$ (none covering $i$), and has a unique length-$2$ edge attaching terminal $i$ to a unit tree on $\{1, \dots, i-1\}$ (at $i = 2$, the alternative is a two-spoke unit path). From a tree without Steiner leaves, $1$ addition cannot accompany deletions; $2$ additions with $1$ deletion cannot introduce a new vertex (forcing a double edge to the newcomer); $2$ unit additions without deletion must extend through a fresh hub. The odd step $2q+1$ allows cost increase $2$, and the pair $(2q+1, 2q+2)$ allows total increase $3$. An increase of $1$ at $2q+1$ is impossible because the isolated terminal $2q$ cannot reconnect to an old hub. Thus step $2q+1$ costs $2$; unless it adds a fresh two-spoke hub, step $2q+2$ lacks an upgradable double edge (similarly for the initial two-spoke alternative). Hence step $2q+1$ adds a fresh two-spoke hub, and step $2q+2$ upgrades the old double edge through that hub while attaching $2q+2$ by a double edge. The ratios $(3q-1)/(2q) \to 3/2$.

Conversely, on this family, joining terminal $2$ to the root, adding two spokes from the root and $i$ to a fresh hub at odd $i \ge 3$, and replacing the root edge to $i-2$ by a spoke to the preceding hub while joining $i$ to the root at even $i \ge 4$ uses $\le 3$ edits per step and achieves cost $3q - 1$ at $2q$ and $3q + 1$ at $2q + 1$, matching $3/2$ exactly.
\end{proof}

\subsection{
Tight Bursty Insertions-Only Tradeoffs}
Algorithm 3 details our approach. It has three components: block partitioning, block processing, global promotion of a vertex.  We prove the following theorem for Algorithm 3. 
To bound the total cost of pending greedy attachments, we first prove the following lemma, which adapts the classical Euler-tour charging argument of Imase and Waxman~\cite{IW91} to non-decreasing block caps.

\vspace{2mm}
\noindent\fbox{\begin{minipage}{\dimexpr\textwidth-2\fboxsep-2\fboxrule\relax}
\textbf{Algorithm 3: Delayed Representatives for Bursty Insertions}
\hrule
\smallskip

\footnotesize
\textbf{State:} A core subtree $T_{\mathrm{core}}$ running Primal Core ($1$ swap per promotion, initialized with the first terminal), and a max-priority queue $Q$ of pending terminals keyed by their original greedy attachment distance $p_v$.
\begin{enumerate}
    \item \textbf{Block Partitioning:} For $s \ge 2$ swaps per burst of size $\le b$, split each burst into $\lfloor s/2\rfloor$ balanced subblocks of size $q = \lceil b / \lfloor s/2\rfloor\rceil$. For $s = 1$, pair consecutive bursts into one block of size $q = 2b$ (promote on even bursts, execute the deferred core swap on odd bursts). For $1$ swap every $t$ serialized arrivals, use $q = t$ with the same odd/even schedule.
    \item \textbf{Processing a Block:} Attach all arrivals in the block greedily to their nearest earlier terminal (core or pending) and insert them into $Q$ with key $p_v$.
    \item \textbf{Global Promotion:} Extract the vertex $v^*$ with the globally largest key in $Q$. Remove its parent edge (carrying its pending subtree intact), attach $v^*$ to its nearest vertex in $T_{\mathrm{core}}$, and execute one Primal Core swap in $T_{\mathrm{core}}$ (costing $\le 2$ swaps per promotion cycle).
\end{enumerate}
\end{minipage}}
\medskip

\begin{lemma}[\bf Clipped Attachment]
\label{lem:clipped-attachment}
Let $v_1, v_2, \dots, v_n$ be a sequence of terminals in a metric space $(X, d)$, partitioned into consecutive blocks $B_1, \dots, B_m$ of size $|B_i| \le q$ each ($q \ge 1$). For each $v \neq v_1$, let $p_v := d(v, \{v_1, \dots, v_{\mathrm{idx}(v)-1}\})$ be its greedy attachment distance to earlier terminals (with $p_{v_1} = 0$), and let $M$ denote the cost of an optimal Steiner tree on $\{v_1, \dots, v_n\}$. Then for any non-decreasing sequence of nonnegative caps $0 \le z_1 \le z_2 \le \dots \le z_m$ with $Y := \sum_{i=1}^m z_i$, and any parameter $\gamma \in (0, 1]$,
\[
\sum_{i=1}^m \sum_{v \in B_i} \min(p_v, z_i) \;\le\; \gamma Y \;+\; 4\bigl(1 + \log_3(q/\gamma)\bigr) M.
\]
In particular, taking $\gamma = 1$ gives $\sum_{i=1}^m \sum_{v \in B_i} \min(p_v, z_i) \le Y + 4(1 + \log_3 q) M$.
\end{lemma}

\begin{proof}
For each $v \in B_i$, set $w_v := \min(p_v, z_i)$ (so $w_{v_1} = 0$). Let $P$ be an Euler tour obtained by doubling an optimal Steiner tree on $\{v_1, \dots, v_n\}$, so $w(P) \le 2M$. Since $P$ is a closed tour visiting both $v_1$ and every $v \neq v_1$, the shorter arc along $P$ between $v_1$ and $v$ has length at most $w(P)/2$, by the triangle inequality, $w_v \le p_v \le d(v, v_1) \le w(P)/2$.

Partition the non-initial terminals into small-cap and large-cap vertices:
\[
S_{\mathrm{small}} := \Bigl\{v \in B_i \setminus \{v_1\} : w_v \le \frac{\gamma z_i}{q}\Bigr\}, \qquad
S_{\mathrm{large}} := \Bigl\{v \in B_i \setminus \{v_1\} : w_v > \frac{\gamma z_i}{q}\Bigr\}.
\]
Because each block has $|B_i| \le q$, the small-cap vertices contribute at most
\[
\sum_{v \in S_{\mathrm{small}}} w_v \;\le\; \sum_{i=1}^m |B_i| \cdot \frac{\gamma z_i}{q} \;\le\; \gamma \sum_{i=1}^m z_i \;=\; \gamma Y.
\]

For each $v \in S_{\mathrm{large}}$, let $A_v \subset P$ be the open arc along $P$ centered at $v$ of radius $w_v / 4$, which has length $\operatorname{len}(A_v) = w_v / 2 \le w(P)/4$ (and thus does not wrap around $P$). Suppose $u, v \in S_{\mathrm{large}}$ satisfy $u \prec v$ ($u$ arrives before $v$) and $A_u \cap A_v \neq \emptyset$. Then the distance along $P$ between $u$ and $v$ is strictly less than $w_u/4 + w_v/4$, whereas greedy attachment gives $d(u, v) \ge p_v \ge w_v$. Hence
\[
w_v \;\le\; d(u, v) \;<\; \frac{w_u}{4} + \frac{w_v}{4} \;\implies\; w_u \;>\; 3 w_v.
\]

Now fix any point $x \in P$, and let $u_1 \prec u_2 \prec \dots \prec u_k$ be all vertices in $S_{\mathrm{large}}$ whose arcs $A_{u_j}$ contain $x$, ordered by arrival time. If $k \ge 1$, repeated application of the $3\times$ chronological decay yields $w_{u_1} > 3^{k-1} w_{u_k}$. On the other hand, $u_1 \prec u_k$ implies $i(u_1) \le i(u_k)$, and monotonicity of the caps gives $w_{u_1} \le z_{i(u_1)} \le z_{i(u_k)}$. Since $u_k \in S_{\mathrm{large}}$ has $w_{u_k} > \gamma z_{i(u_k)} / q > 0$, we obtain
\[
z_{i(u_k)} \;\ge\; w_{u_1} \;>\; 3^{k-1} w_{u_k} \;>\; 3^{k-1} \cdot \frac{\gamma z_{i(u_k)}}{q}
\;\implies\; 3^{k-1} \;<\; \frac{q}{\gamma}
\;\implies\; k \;<\; 1 + \log_3(q/\gamma).
\]
Thus every point $x \in P$ is covered by at most $1 + \log_3(q/\gamma)$ arcs $A_v$ with $v \in S_{\mathrm{large}}$. Integrating over $P$ gives
\[
\sum_{v \in S_{\mathrm{large}}} \frac{w_v}{2}
\;=\; \sum_{v \in S_{\mathrm{large}}} \operatorname{len}(A_v)
\;\le\; \bigl(1 + \log_3(q/\gamma)\bigr) w(P)
\;\le\; 2\bigl(1 + \log_3(q/\gamma)\bigr) M.
\]
Multiplying by $2$ and adding the small-cap bound yields $\sum_{i=1}^m \sum_{v \in B_i} w_v \le \gamma Y + 4(1 + \log_3(q/\gamma)) M$.
\end{proof}

\begin{theorem}[{\bf Tight Bursty Insertions-Only Tradeoffs}]
\label{thm:part2-bursts}
For insertions-only Steiner tree with worst-case swap budget $s \ge 1$:
\begin{enumerate}
    \item \emph{Bounded Bursts (size $\le b$):} Algorithm~3 achieves $O(1 + \log(1 + b/s))$, matching the $\Omega(1 + \log(1 + b/s))$ lower bound. Thus a size-only budget $f(b)$ yields $O(1)$-competitiveness iff $\inf_b f(b)/b > 0$.
    \item \emph{Sparse Serial Swaps ($1$ swap per $t$ arrivals):} Algorithm~3 achieves $\Theta(1 + \log t)$, exponentially improving Gu--Gupta--Kumar's $2^{O(t)}$ upper bound.
    \item \emph{Arbitrary Bursts ($m$ bursts, $k$ total arrivals, fixed $s \ge 1$):} The tight ratio is $\Theta(\min\{m, 1 + \log(1 + k - m)\})$.
    \item \emph{Directed Graphs (asymmetry $\alpha$):} Any deterministic algorithm with fixed $s \ge 1$ arc removals per burst has competitive ratio $\Omega(\min\{\alpha, m\})$.
\end{enumerate}
\end{theorem}

\begin{proof}
\emph{Upper bound for (1) and (2):} On completed blocks, let $d_i$ be the key extracted in block $i$ ($0$ if empty), $z_i = \min_{h \ge i} d_h$, and $Y = \sum_i z_i$. For each extracted key $d_h$ born in block $i$, all extractions in $[i, h]$ are $\ge d_h$, so $z_i = z_h \le d_h$; hence distinct extracted vertices pay $Y \le A(1) = \sum_v \min(p_v, z_{i(v)})$. Place terminals on a circular shortcut tour of length $\le 2M$ and center an arc of radius $a_v/4$ at each positive $a_v = \min(p_v, cz_{i(v)})$. At any common point, an earlier arc $a$ and later arc $a'$ satisfy $a' \le p_{\mathrm{later}} \le (a + a')/4$, so covering arc sizes decay at least threefold. Splitting arcs at ratio $R = 8qc$ gives the Clipped Attachment (Lemma \ref{lem:clipped-attachment}): $A(c) \le 4M(1 + \log_3(8qc)) + Y/8$. Absorbing $Y/8$ bounds total pending weight by $A(1) = O(M(1 + \log q))$. Unfinished odd bursts or serial prefixes add at most $2MH_q = O(M(1 + \log q))$ by tour packing $p_{(j)} \le 2M/j$, while $w(T_{\mathrm{core}}) = O(M)$.

\emph{Lower bound for (1) and (3):} Glue $N = 4(s+1)(d+1)$ copies of depth-$d$ Imase--Waxman unit diamonds at one root ($\operatorname{OPT} \le N$). In each of $d$ bursts, reveal one midpoint per active segment on the less-covered branch; each copy untouched by swaps costs $\Omega(d)$, and at most $2s(d+1)$ copies are touched. Choosing $d = \Theta(\log(b/s))$ (with $N 2^{d-1} \le b$) proves (1); choosing $d = \Theta(\min\{m, \log(1 + k - m)\})$ proves the lower bound in (3), matched by running GGK \cite{GGK16} on one representative per burst and greedy attachment on extras.

\emph{Directed obstruction (4):} Glue $N = 2s$ copies at a root, each with $Nm^2 + 1$ hubs at unit distance from the root and one sink per nonempty hub subset with incoming arcs of cost $1/\alpha$ (reverse arcs cost $\alpha$). Each round, request in each copy the sink for unreached hubs, forcing $(N-s)m$ unit arcs against offline cost $\le N(1 + m/\alpha)$, yielding $\Omega(\min\{\alpha, m\})$.
\end{proof}

\section{Deletions-Only and Bursty Steiner Trees}
\label{sec:part3}

We first discuss where do the bounds for Deletions-Only regime come from. 

\vspace{1mm}
\noindent\textbf{Why $2$ swaps give exact $4$, and why $1$ swap fails for fixed-rank rules:} Each physical edge stores the list of original MST edge lengths concatenated into it by Extension Lock. By induction, every entry on the path between two live terminals is at most their distance (\emph{path invariant}). At threshold $x$, immediately before the last slot scoring $< x$, every list has at most $1$ heavy entry ($\ge x$), so Euler's formula bounds heavy entries by $2t - 3 \le 2(m+d) - 1$. Each slot removing a list with $\ge 2$ heavy entries and replacing it by the cheapest live crossing pair removes $\ge 2$ heavy entries and adds $\le 1$, saving $\ge 1$. Thus $2d$ slots cancel $2d$ completely, leaving $\le 2m$ heavy entries and $w(T) \le 2W \le 4M$. With only $1$ slot per deletion, $1$ saving per deletion leaves a linear $+d$ residual; Theorem~\ref{thm:part3-2swap} turns this into an explicit comb-and-arm counterexample defeating every fixed-rank $r \ge 2$ one-slot rule regardless of ties.

\vspace{1mm}
\noindent\textbf{Why $(2+\varepsilon)$ needs only $O(1/\varepsilon)$ edits:} Penalizing empty nodes of degree $\le k = 1 + \lceil 8/\varepsilon\rceil$ via $P_x = t - 1 + \sum_{v\text{ empty}} \min\{2, 1 + (\deg v - 2)/k\}$ makes each of $2k+3$ slots save $\ge 1/k$, driving $P_x \le (1 + 2/(k-1))m + 2$. A bounded output-correction pass repairs the $\le k$ heavy lists above $W/k$ without modifying the persistent tree, yielding $w(R) \le (1 + 2/(k-1) + 2/k)W \le (2+\varepsilon)M$ in $\le 60 + 32\lceil 8/\varepsilon\rceil$ edits.

\vspace{1mm}
\noindent\textbf{Why $5s \ge 9b$ ($s \ge 1.8b$) breaks the $s \ge 2b$ repeated-burst barrier:} In addition to counting $h - 1$ internal degree-$2$ nodes inside a physical list, Algorithm~7 credits empty degree-$3$ quotient endpoints, raising the per-slot drop to $5$ against a quiet-state coefficient of $8$ and deletion increment $1$, which closes the balance whenever $5s \ge 9b$.

\vspace{1mm}
\noindent\textbf{Why sparse repeated bursts ($1 \le s < 9b/5$) use a $(1+\alpha)$-moment potential:} A unit-line interval schedule (Proposition~\ref{prop:part3-lb}) proves that every cheapest-live-cut list policy can be forced to leave a list of length $\Omega_{b,s}(\log m)$ after $m$ bursts, so uniform list-length bounds are impossible. Instead, scoring lists by their entry count $h$ and tracking $\Phi = \sum (h^{1+\alpha} - 1)$ with $\alpha = s/(64(b+2s))$ proves $\Delta\Phi \le 4(b+2s)$ per burst, capping maximum list length at $(1 + 4m(b+2s))^{1/(1+\alpha)}$.

\subsection{Tight Deletions-Only $(2+\varepsilon)$-Competitiveness}
We approach is described in Algorithm 4. We prove the following theorem. 

\vspace{2mm}
\noindent\fbox{\begin{minipage}{\dimexpr\textwidth-2\fboxsep-2\fboxrule\relax}
\textbf{Algorithm 4: Penalized List-of-Lengths for Deletions-Only}
\smallskip
\hrule
\smallskip
\footnotesize
\textbf{Initialization:} Start from a terminal MST; each edge stores a singleton list containing its length. Expand each list conceptually into a path of abstract edges carrying its entries.
\begin{enumerate}
    \item \textbf{Deletion Event:} Unmark the deleted terminal and apply Extension Lock (pruning discards lists; suppressing a degree-$2$ dead vertex concatenates its two incident lists).
    \item \textbf{Penalized Slots (repeat $2k+3$ times, $k = 1 + \lceil 8/\varepsilon\rceil$):} At threshold $x$, contract entries $< x$. Choose the largest threshold $x$ admitting an empty quotient node of degree $\le k$ incident to a heavy entry ($\ge x$). Exchange that entry's entire physical edge for the cheapest live pair across its cut (giving the new edge a singleton list of its distance), and apply Extension Lock (pad if none exists).
    \item \textbf{Output Correction (on a copy, when $W > 0$):} Repeatedly exchange any list containing an entry $\ge W/k$ that is not a single live-live edge for the cheapest live pair across its cut, and apply Extension Lock. Report the resulting tree $R$.
\end{enumerate}
\end{minipage}}
\medskip

\begin{theorem}[{\bf Tight Deletions-Only $(2+\varepsilon)$-Competitiveness}]
\label{thm:part3-eps}
Starting from a terminal MST, for every $0 < \varepsilon < 1$, Algorithm~4 maintains a $(2+\varepsilon)$-competitive tree using at most $60 + 32\lceil 8/\varepsilon\rceil = O(1/\varepsilon)$ worst-case primitive edits per deletion.
\end{theorem}

\begin{proof}
At threshold $x$, let $t$ be the occupied node count and $m$ the number of final terminal-MST edges $\ge x$. Every empty node has degree $\ge 2$. Define $P_x = t - 1 + \sum_{v\text{ empty}} \min\{2, 1 + (\deg v - 2)/k\}$, which dominates the heavy entry count by Euler's formula. By induction, the path invariant holds: every entry on the path between two live terminals is at most their distance.

For every $x$ up to a slot's score, refinement splits the chosen empty node into empty nodes of degree $\le k$, the replacement is heavy by the path invariant, and removing the list eliminates an empty node or reduces its degree, saving $\ge 1/k$ in $P_x$. Unmarking costs $\le 1$. Immediately before the last slot scoring $< x$ (or initially), $t - 1 \le m + d$ for $d$ subsequent deletions, and every empty node has degree $> k$, so there are at most $(t-1)/(k-1)$ empty nodes. The boundary slot adds $\le 2$. Since $(2k+3)/k \ge 2 + 2/(k-1)$, the $(2k+3)d$ scoring slots drive $P_x \le (1 + 2/(k-1))m + 2$.

In the output correction, contracting live metric clusters connected below $W/k$ shows that the new heavy links form a forest of at most $k$ edges. Above $W/k$ the heavy count is at most $m$; below $W/k$ no exchange increases the count. Integrating gives $w(R) \le (1 + 2/(k-1) + 2/k)W \le (2+\varepsilon)M$. Undoing the previous copy's $\le k$ repairs, executing the deletion plus $2k+3$ slots, and applying the new $\le k$ repairs costs at most $8(2k+3) + 16k + 4 \le 60 + 32\lceil 8/\varepsilon\rceil$ edits.
\end{proof}

\subsection{
Exact $4$ in $2$ Swaps, and Fixed-Rank $1$-Slot Refutation}
We describe our approach in Algorithm 5. We prove the following theorem.

\vspace{2mm}
\noindent\fbox{\begin{minipage}{\dimexpr\textwidth-2\fboxsep-2\fboxrule\relax}
\textbf{Algorithm 5: $2$-Swap List-of-Lengths for Exact Ratio $4$ }
\hrule
\footnotesize
\begin{enumerate}
    \item Initialize from a terminal MST with singleton edge-length lists.
    \item On each deletion, unmark and apply Extension Lock (concatenating lists on suppression).
    \item Repeat $2$ times: choose a physical edge whose list has the largest second-largest entry (counting multiplicities; singletons score $0$). If score $> 0$, replace that edge by the cheapest live pair across its cut with a singleton list, and apply Extension Lock.
\end{enumerate}
\end{minipage}}
\medskip

\begin{theorem}[{\bf Exact $4$ in $2$ Swaps and Fixed-Rank $1$-Slot Refutation}] ~~~~~~
\label{thm:part3-2swap}
\begin{enumerate}
    \item Algorithm~5 maintains $w(T) \le 2W \le 4\operatorname{OPT}$ using at most $2$ swaps ($\le 20$ primitive edits) per deletion.
    \item Conversely, for any fixed integer $r \ge 2$, the one-slot List-of-Lengths rule that scores each list by its $r$-th largest entry (padding at $0$) and exchanges a maximum-score list for the cheapest live crossing pair has unbounded competitive ratio regardless of tie-breaking.
\end{enumerate}
\end{theorem}

\begin{figure}[t]
\centering
\includegraphics[width=\textwidth]{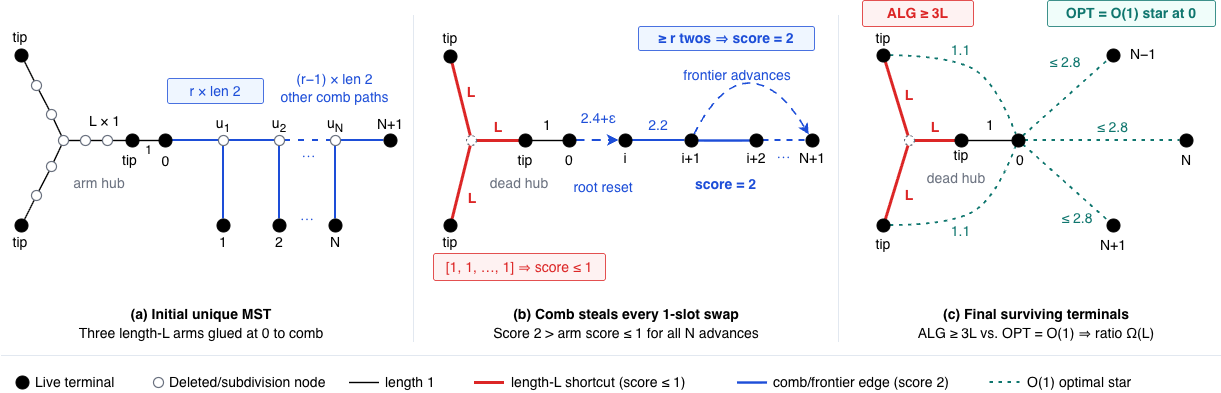}
\caption{Illustration of the fixed-rank $1$-slot List-of-Lengths refutation in Theorem~\ref{thm:part3-2swap}(2). \textbf{(a)}~Initial unique MST: three length-$L$ unit arms glued at root $0$ to a subdivided comb whose first spine segment $0u_1$ has $r$ edges of length $2$ and all other comb edges have $r-1$. \textbf{(b)}~After deleting the arm hub (which remains as a dead degree-$3$ vertex), arm interiors, and comb subdivisions, the three compressed arm shortcuts hold only $1$'s (score $\le 1$), while the advancing comb frontier repeatedly presents $\ge r$ entries of length $2$ (score $2$), stealing every slot across all $N$ advances. \textbf{(c)}~In the final state, the algorithm still pays $\ge 3L$ on the untouched arm shortcuts while all surviving terminals admit an $O(1)$-cost star at $0$.}
\label{fig:1slot-refutation}
\end{figure}

\begin{proof}
For (1), fix $x > 0$ and let $m$ count final MST edges $\ge x$. Start immediately before the last slot scoring $< x$ (or initially), with $d$ subsequent deletions. At start each list has $\le 1$ heavy entry ($\ge x$), occupied components satisfy $t \le m + 1 + d$ by the path invariant, and empty components have degree $\ge 3$, giving $\le 2t - 3$ heavy entries. The boundary slot adds $\le 1$, and each of the $2d$ subsequent scoring slots removes $\ge 2$ heavy entries and adds $\le 1$, leaving $\le 2m$ heavy entries. Integrating gives $w(T) \le 2W \le 4M$.

For~(2) (illustrated in Figure~\ref{fig:1slot-refutation}), for integer $L \ge 2$, take three length-$L$ unit arms from a hub to tips, with one tip joined to root $0$ by a unit edge; complete tips and root with missing distances $1.1$. Set $P = 1 + 3(L-1)$, $m = P - 2$, $N = P + (r-2)m$. Glue a comb at $0$ with spine $0, u_1, \dots, u_N, N+1$ and teeth $u_i i$. Subdivide every comb edge into $r-1$ edges of length $2$, except the first into $r$. Set all other comb pair distances to $2.8$, overriding consecutive numbered pairs to $2.2$ and $0j$ ($j \ge 2$) to $2.4 + j/(10(N+2))$, and take shortest paths (the prescribed tree is the unique MST). Delete the arm hub, all $u_i$, and all comb subdivisions, finishing on the first spine segment (all earlier slots pad). The last deletion forces cutting $0u_1$ and adding $01$; deleting all arm interiors forces $P$ frontier advances (arm scores $\le 1$). Deleting numbered terminals $1, 2, \dots$ in $m$ blocks of $r-1$ forces $r-2$ advances and $1$ unique root reset per block, leaving two numbered vertices after $N$ advances while $N+1$ stays beyond the frontier. The three arm shortcuts cost $3L$ while surviving terminals admit an $O(1)$-cost star at $0$.
\end{proof}

\subsection{Bursty Deletions-Only and the $5s \ge 9b$ Upgrade}
We describe our approach in Algorithms 6 and 7. The case of $1\leq s\leq 9b/5$ is handled in Algorithm 6 where as the case of $5s\geq 9b$ is handled in Algorithm 7.

\vspace{2mm}
\noindent\fbox{\begin{minipage}{\dimexpr\textwidth-2\fboxsep-2\fboxrule\relax}
\textbf{Algorithm 6: Most-Entries List-of-Lengths for Sparse Repeated Bursts} 
\hrule
\footnotesize
\begin{enumerate}
    \item Initialize from a terminal MST with singleton edge-length lists.
    \item On each deletion burst of size $\le b$, unmark all deleted terminals and apply Extension Lock.
    \item Repeat $s$ times ($1 \le s < 9b/5$): choose a physical edge whose list has the most entries (pad if all counts are $1$). Replace that edge by the cheapest live pair across its cut with a singleton list, and apply Extension Lock.
\end{enumerate}
\end{minipage}}
\medskip

\noindent\fbox{\begin{minipage}{\dimexpr\textwidth-2\fboxsep-2\fboxrule\relax}
\textbf{Algorithm 7: Degree-3-Credited List-of-Lengths ($5s \ge 9b$)}

\hrule
\footnotesize
\begin{enumerate}
    \item Initialize from a terminal MST with singleton length lists.
    \item On each burst of at most $b$ deletions, unmark deleted terminals and apply Extension Lock.
    \item Repeat $s$ times: at threshold $x > 0$, contract abstract entries $< x$. For each physical list with $h \ge 1$ heavy entries ($\ge x$), define its score
    \[
    g_x = (h - 1) + \#\{\text{ends of its heavy path at empty degree-}3\text{ quotient nodes}\}.
    \]
    Select a list attaining $g_x \ge 5$ at the \emph{largest possible} $x$, exchange its physical edge for the cheapest live pair across its cut (resetting to a singleton list), and apply Extension Lock (pad if none exists).
\end{enumerate}
\end{minipage}}
\medskip

\begin{theorem}[{\bf History-Independent $16$-Competitiveness for $5s \ge 9b$}]
\label{thm:part3-95}
For integers $b, s \ge 1$ with $5s \ge 9b$, Algorithm~7 maintains
\(
w(T) \le 8w(\operatorname{MST}(A)) \le 16\,\operatorname{OPT}(A)
\)
after every burst of at most $b$ deletions, using at most $s$ exchanges and $4b + 8s$ worst-case primitive edits (including cleanup). Moreover, $9/5$ is tight for degree-credited list accounting: generalizing the empty-branch penalty to integer $F \ge 1$ (degree-$3$ credit $F-1$) and score threshold to $G \ge 1$ forces $(C + F - 1)/G \ge 9/5$ via subdivided degree-$4$ and cubic quiet trees.
\end{theorem}

\begin{proof}
At threshold $x > 0$, let $t$ count occupied quotient nodes, $z$ empty degree-$2$ nodes (which lie strictly inside physical lists), $u$ empty nodes of degree $\ge 3$, and $u_3$ empty degree-$3$ nodes. Because an empty contracted component has external degree
\[
2 + \sum_{v\text{ inside}}(\deg_{\mathrm{abstract}} v - 2),
\]
with each term nonnegative, an empty degree-$3$ endpoint refines to another empty degree-$3$ endpoint as $x$ decreases. Thus $g_x$ is monotone nondecreasing as $x$ decreases.

Define $P_x = t - 1 + z + 2u$, which dominates the heavy entry count by Euler's formula. Unmarking adds at most $1$ to $P_x$ and cleanup never increases it. By the path invariant, cutting a heavy list forces a heavy replacement, eliminates its $h - 1$ internal degree-$2$ nodes, and reduces the degree of each empty degree-$3$ endpoint (saving $1$ each), so $P_x$ drops by at least $g_x \ge 5$. Cutting an entirely light list splits at most one quotient node and increases $P_x$ by at most $2$.

At a quiet threshold ($g_x \le 4$, $t \ge 2$), suppressing the $z$ nodes shows $z \le 4(t + u - 1) - 3u_3$. Degree summation gives $u_3 + 2(u - u_3) \le t - 2$, whence
\[
P_x \le 5(t - 1) + 6u - 3u_3 \le 8(t - 1) - 3.
\]
Fix a final live set $A$ with $|A| \ge 2$ and $k$ final MST edges $\ge x$ (if $k = 0$, no heavy entries survive). Starting immediately before the last slot with chosen threshold $< x$ (or at initialization), let $d$ count subsequent individual deletions. Then $t \le k + 1 + d$, so after the boundary slot $P_x \le 8(k + d)$. The $s\lceil d/b\rceil$ subsequent complete-burst slots each save at least $5$, giving
\[
P_x^{\mathrm{final}} \le 8k + 9d - 5s\lceil d/b\rceil \le 8k.
\]
Integrating over $x > 0$ yields $w(T) \le 8w(\operatorname{MST}(A)) \le 16\,\operatorname{OPT}(A)$. Each deletion requires at most $1$ leaf removal and $1$ suppression ($\le 4$ edits), and each exchange requires at most $2$ edge changes and $2$ suppressions ($\le 8$ edits), giving $4b + 8s$ edits.
\end{proof}

\begin{theorem}[{\bf Upper Bounds for Single and Sparse Repeated Deletion Bursts}]
\label{thm:part3-bursts}
Starting from a terminal MST, for deletion bursts of size $\le b$ with $s$ swaps per burst:
\begin{enumerate}
    \item \emph{Single burst ($s \ge 1$):} Cutting edges longer than $a = w(H)/(s+1)$ (where $H$ is the survivor MST) and reconnecting occupied components yields $w(T)/\operatorname{OPT} \le 2(1 + b/(s+1))$.
    \item \emph{Dense repeated bursts ($s \ge 2b$):} Serializing Algorithm~5 achieves exact ratio $4$.
    \item \emph{Sparse repeated bursts ($1 \le s < 9b/5$):} Setting $d = b + 2s$, $\alpha = s/(64d)$, and $p = 1+\alpha$, Algorithm~6 achieves competitive ratio at most $4(1 + 4md)^{1/p}$ after $m$ bursts.
\end{enumerate}
\end{theorem}

\begin{proof}
For (1), contracting edges $\le a$ leaves $\le s + 1$ occupied components (by MST bottleneck optimality of $H$), connected by $\le s$ exchanges from $H$; below $a$ heavy counts are $\le N_H(y) + b$ and above $a$ only selected links survive, giving $w(T) \le w(H) + ba$.

For (3), let $h$ be a list's entry count and $\Phi = \sum (h^p - 1)$, initially $0$. Each burst has $\le d$ concatenations; merging $c$ lists to length $H$ increases $\Phi$ by $\le (1 - c^{-\alpha})H^p + c - 1 \le (c-1)(1 + \alpha H^p)$ by convexity. Let $T$ be the minimum pre-slot maximum list length in a burst, and split immediately before its first occurrence (after $r$ earlier slots). Up to the split, surviving lists cost $\le d(1 + \alpha T^p)$, while the $r$ exchanged lists consumed disjoint groups of $c_i$ inputs ($\sum c_i \le r + d$) worth $\ge T^p c_i^{-\alpha} - c_i$. If $r \ge s/2$, Jensen's inequality and $\alpha \ln(1 + 2d/s) \le 1/32$ give savings $\ge r T^p (1 + d/r)^{-\alpha} \ge s T^p / 4$. From the split onward, each slot with maximum $H$ removes $H^p - 1$ and its two concatenations cost $\le 2 + 2\alpha(4H)^p$, giving net change $\le 3 - H^p/2$, supplying the same $sT^p/4$ saving if $r < s/2$. In either case $\Delta\Phi \le d + (r+d) + 3(s-r) + (\alpha d - s/4)T^p \le 4d.$ Thus after $m$ bursts, maximum list length is $\le (1 + 4md)^{1/p}$. At threshold $x$, contracting lists without heavy entries leaves empty components of degree $\ge 3$, so the path invariant bounds heavy lists by $2N_H(x)$; integrating and multiplying by max list length gives $w(T) \le 2(1 + 4md)^{1/p}W \le 4(1 + 4md)^{1/p}M.$
\end{proof}

\begin{proposition}[{\bf Burst Lower Bounds, Zero-Swap Ratio, and Obstructions}] ~~~~~
\label{prop:part3-lb}
\begin{enumerate}
    \item {\bf Expander lower bound:} On a bounded-degree expander with $N \ge b$, partitioning any initial tree into edge-disjoint connected blocks of $q = \lfloor N/p\rfloor$ to $2q$ edges ($p = \lceil Cs + \log N\rceil$) and keeping vertices visited by two independent stationary lazy walks of length $p$ forces competitive ratio $\Omega(1 + \log(1 + b/s))$ in a single burst for all $s \ge 1$, even with free Extension Lock.
    \item {\bf Uniform list-length refutation:} On a unit line with $1 \le s < b$, every cheapest-live-cut list policy starting from the MST can be forced to leave a list of length $\Omega_{b,s}(\log m)$ after $m$ bursts (partitioning into $N = \lceil (b+1)(1 - s/b)^{-H}\rceil$ intervals of $H+1$ edges and deleting interior vertices from left to right in $H$ rounds leaves at least one untouched interval of length $H+1$ with $m \le HN$).
    \item {\bf Zero-swap deletion ratio:} Starting from a terminal MST, after $H$ deletions with $0$ swaps (and free Extension Lock), the worst-case competitive ratio is $\Theta(H+1)$ (attained by a $3$-arm star of length $L = \lfloor(H+2)/3\rfloor$ with tip clique edges $3/2$).
    \item {\bf Refutation of post-erasure survival trees ($s < b$):} Attempting to prove an $m$-dependent competitive-ratio lower bound for $s < b$ by gluing $n_0 = \lceil(b+1)(1 - s/b)^{-H}\rceil$ copies at a root, running $H$ disqualification rounds, and erasing disqualified copies in later bursts fails: erasing the Round-$1$ disqualified copies grants exponentially more swap slots than the $(b+2)(Q-1)$ slots needed to repair all $\le b+2$ surviving candidates to their local MSTs.
\end{enumerate}
\end{proposition}

\section{Structural Barrier Theorems}
\label{sec:barriers}

To understand why our bounds in Fully-Dynamic and Deletions-Only regimes are hard to improve via local potential rules, adaptive $1$-swap rules, or by eliminating dead Steiner vertices completely, we establish three groups of formal barrier theorems.

\vspace{2mm}
\noindent{\bf Barriers for Near-Linear $(2+\varepsilon)$ Fully-Dynamic Recourse.}
Switching from base $K = 1 + u$ to the base-$2$ geometric potential $\Phi_x(T) = \sum_{j \ge 0} N_T(2^j x) + P_x(T)$ (with $G_a(t) = \sum_{j \ge 0} \min(a, 2^{-j}t)$) drops the live-exchange, high-level tracking, and zero-penalty subdivision-compression core to $O(\varepsilon^{-1}\log(1/\varepsilon))$ slots. However, empty-node elimination hits two sharp walls:

\begin{theorem}[{\bf Single-Edge Redirection and List-Hybrid Barriers}]
\label{thm:bar-single}
Under any base-$2$ local certificate with per-slot saving $\gamma a$ ($\gamma \le 2u/K$ on a tight triangle with tree lengths $1, 1/2$ and missing distance $F \uparrow 1/K$) and update charge $Aa$ ($s\gamma \ge A$):
\begin{enumerate}
    \item Original $k^6$-redirection forces $s = \Omega(u^{-2}\log(1/u))$, and mandatory elimination of a degree-$k$ unit empty star forces $s = \Omega(u^{-2})$.
    \item For \emph{selective} single-edge redirection with arbitrary degree penalties $P_x = \sum_{v\text{ empty}} p_{\deg v}$ ($p_d \ge 0$), gluing $m$ unit empty stars of degree $d$ forces $q_d - q_{d-1} \ge \min\{1/2, (q_d + 1/2)/(d + q_d)\}$ ($q_d = p_d / 2$), whence $q_d \ge (d-2)/(8 + 4\ln d)$ and $s = \Omega(\varepsilon^{-2}/\log(1/\varepsilon))$.
    \item Direct List-of-Lengths hybrids fail on star-center insertions, which break the Part~III path-length invariant across all leaves simultaneously.
\end{enumerate}
\end{theorem}

\begin{theorem}[{\bf Exponential Block-Budget Barrier for Connected Full-Block Elimination}]
\label{thm:bar-block}
Consider unclipped base-$2$ full-block-credit elimination with zero boundary loss: at threshold $z > 0$, any connected empty block whose projected representation has $s$ empty branch vertices and $d$ outgoing branches with $s + d \le k$ (ignoring all degree-$2$ subdivisions) is replaced by a live branch-spanning tree of lengths $F_1, \dots, F_{d-1}$ whenever $$\sum_{R_0} G_a(\ell) - \sum_Q G_a(\beta\ell) - \sum_{i=1}^{d-1} G_a(F_i) \ge u(s + d - 1)\min(a, z)$$ for all $a > 0$.

For every integer $k \ge 4$, a reachable subdivision-free multiscale binary tree leaves all slots idle with reported ratio approaching
\[
2 + \frac{2}{A + 1}, \qquad m = \lfloor(k-2)/2\rfloor,\quad h = \lfloor\log_2(m+1)\rfloor,\quad A = h + \frac{m - (2^h - 1)}{2^h} = \Theta(\log k).
\]
Consequently, achieving $(2+\varepsilon)$-competitiveness requires an exponential block budget $k = 2^{\Omega(1/\varepsilon)}$.
\end{theorem}

\begin{proof}[Proof Sketch]
Take a root of degree $b = k + 1$ whose children are roots of complete binary trees of depth $H$, with edges leaving depth $i$ having length $t_i = 2^{-i}$. Set $c = 2 - \frac{2}{A+2}$ and attach a leaf-sharing copy tree with vertices at heights $ct_i / 2$ (shortest-path metric). Insert original vertices breadth-first, then delete internal vertices breadth-first. Every original pair's distance dominates its maximum tree-path edge (no exchanges fire). Any connected empty block of size $s + d \le k$ avoids the root ($s \le m$), has total scale $S = \sum_{v \in C} t_{\mathrm{depth}(v)} \le A t_i$ (where $i$ is its shallowest depth), and removes weight $2t_i + 2S$. By ultrametric subtree separation, every branch-spanning tree costs at least $c(2t_i + S) \ge 2t_i + 2S$ since $(2 - c)A = 2c - 2$, so every block is refused. The final tree has $w(R) = b(H+1)$ while $2M = w(P) = cb(1 + H/2)$, giving $w(R)/M = \frac{4}{c}\frac{H+1}{H+2} \to 2 + \frac{2}{A+1}$.
\end{proof}

\vspace{2mm}
\noindent{\bf Barriers for $1$-Swap Deletions and $4$-Swap in Fully-Dynamic.}

\begin{theorem}[{\bf Refutation of Adaptive $1$-Swap Deletion Rules and $4$-Swap Fully-Dynamic}]
\label{thm:bar-1swap}
Starting from a unique terminal MST with $1$ prescribed cheapest-live-cut exchange per deletion (plus Extension Lock):
\begin{enumerate}
    \item All four natural adaptive/physical scoring rules
    \[
    \max S, \qquad \max D, \qquad \max(S - F), \qquad \max(D - F)
    \]
    (where $S, D, F$ denote list sum, physical length, and cheapest live cut distance, including longest-first improving exchanges with any fixed multiplicative gate $D > KF$, $K > 1$) have unbounded competitive ratio.
    \item In Case~II of Gupta--Kumar~\cite{GK14} (Section 4), deactivating six degree-$1/2$ zombie clusters requires dropping the upper-edge count $m_{>\ell}$ by $3$ when $a_\ell$ drops by $1$ to preserve $m_{>\ell} \le 3a_\ell + 54$, whereas a single exchange drops a threshold edge count by at most $1$.
    \item Under our Fully-Dynamic low-level certificate (Theorem~\ref{thm:part1-frontier}), even with free insertion charges, $n \ge 2$ forces $A \le 1 - 2D - (2n+D)/4 \le -9D/4 < 0$ and $n = 1$ forces $D = K/[2\alpha(K-1)] > 1$, ruling out $s = 4$ swaps.
\end{enumerate}
\end{theorem}

\vspace{2mm}
\noindent{\bf Barriers for Zero-Zombie Bounded-Degree Maintenance.}
Since doubling $\operatorname{OPT}(A)$ and shortcutting yields a degree-$2$ spanning path of weight $\le 2\,\operatorname{OPT}(A)$, a natural alternative to retaining dead Steiner vertices is the \emph{zero-zombie} paradigm (Definition~\ref{def:zero-zombie}), which maintains a strictly terminal-only tree ($V(T) = A$) of bounded maximum degree $\Delta$.

\begin{theorem}[{\bf Zero-Zombie Paradigm Diagnostics}]~~~~~~~
\label{thm:bar-zerozombie}
\begin{enumerate}
    \item \textbf{Tours and paths ($\Delta = 2$):} For every fixed $k \ge 2$, a high-girth Eulerian parity construction proves that $k$-exchange local optima (including $2$-opt, $3$-opt, $4$-opt, and subpath relocation) have unbounded competitive ratio against $\operatorname{OPT}(A)$.
    \item \textbf{Static and bounded-spread guarantees ($\Delta \ge 3$):} Feasible single-swap $K$-stability on a terminal-only tree of max degree $\Delta \ge 3$ guarantees $w(T) \le 2K\frac{\Delta-1}{\Delta-2}\,\operatorname{OPT}(A)$ with zero dead vertices and $2d-1$ immediate deletion edits without degree cascades. At $\Delta = 3$, $K = 2$, longest-first feasible swaps are $O(1)$-competitive on bounded-spread metrics $[r, R]$ in $5(1 + \lceil\log_2(R/r)\rceil)$ swaps.
    \item \textbf{General-metric starvation and $\Delta$-star barriers:} In general metrics, a reachable port-recycling ultrametric construction refutes longest-first feasible swaps at $\Delta = 3$ (with unrestricted fixed ties) for every fixed swap budget $s \ge 2$, forcing $\operatorname{OPT}_f < 2$ and $W = \Omega(L)$. At $\Delta = \Theta(1/\varepsilon)$, deleting a $\Delta$-star center reproduces the $\Omega(\varepsilon^{-2})$ uniform-accounting barrier.
\end{enumerate}
\end{theorem}

\section{Computation Time and Space Complexity}
\label{sec:time-space}

Sections~\ref{sec:part1}--\ref{sec:part3} establish tight worst-case edge recourse bounds in arbitrary finite metric spaces $(V, d)$ of size $n = |V|$ with $O(1)$-time distance access. In this section, we analyze and optimize the \emph{computation time} and \emph{space complexity} of our algorithms strictly within the finite metric-space model $(V, d)$. In Section~\ref{sec:baseline-poly}, we first show that Algorithms~1--7 as written run in deterministic worst-case $O_\varepsilon(n^2)$ time per update (or burst) using only $O(n)$ auxiliary space ($O(n^2)$ total space when storing the metric explicitly). In Section~\ref{sec:sublinear-metric}, we then upgrade every regime from polynomial baseline time to \emph{sublinear worst-case update time} against an adaptive adversary while preserving our constant worst-case recourse guarantees. Table~\ref{tab:time-space} compares the baseline polynomial bounds and the upgraded sublinear bounds side by side.

\begin{table}[h]
\centering
\scriptsize
\renewcommand{\arraystretch}{1.15}
\begin{tabularx}{\textwidth}{@{}>{\raggedright\arraybackslash}p{0.24\textwidth} >{\raggedright\arraybackslash}p{0.21\textwidth} >{\raggedright\arraybackslash}p{0.24\textwidth} >{\raggedright\arraybackslash}X@{}}
\toprule
\textbf{Algorithm / Regime} & \textbf{Baseline WC Time (§\ref{sec:baseline-poly}, $O(n)$ aux)} & \textbf{Upgraded Sublinear WC Time (§\ref{sec:sublinear-metric})} & \textbf{Upgraded Space \& Ratio / Recourse} \\
\midrule
Algorithm~1 (Fully-Dynamic $2+\varepsilon$) & $O(\varepsilon^{-2}\ln(2/\varepsilon)\,n^2)$ & $\widetilde{O}(t\sqrt{n}/\varepsilon + E)$ per update & Strict $O(n^2)$ space; $2+\varepsilon$, $O(\varepsilon^{-2}\ln(2/\varepsilon))$ edits \\
Ext.\ Lock (Thm.~\ref{thm:part1-frontier}, $4+\varepsilon$) & $O(s\,n^2)$ & $\widetilde{O}(t\sqrt{n}/\varepsilon + E)$ per update & Strict $O(n^2)$ space; $4+\varepsilon$, $O(\varepsilon^{-1}\ln(2/\varepsilon))$ edits \\
Algorithm~2 (Insertions-Only $2+\varepsilon$) & $O(rn + (r/\varepsilon)\,n^2)$ & $\widetilde{O}(r(t\sqrt{n}/\varepsilon + E))$ per batch & Strict $O(n^2)$ space; $2+\varepsilon$, $\lceil r(1 + 12/\varepsilon)\rceil$ swaps \\
\midrule
Algorithm~3 (Bursty Ins., $s \ge 1$) & $O(bn + s\,n^2)$ & $\widetilde{O}_k(r t n^{1/k})$ per burst & $\widetilde{O}_k(t n^{1+1/k})$ aux; $O(k(1+\log(1+b/s)))$, $s$ swaps \\
Algorithm~4 (Deletions-Only) & $O(n^2 + \varepsilon^{-1} n\log n)$ & $\widetilde{O}_k(t n^{1/k} + \varepsilon^{-1}(t + \varepsilon^{-1}))$ & $\widetilde{O}_k(t n^{1+1/k})$ aux; $4k-2+\varepsilon$, $O(1/\varepsilon)$ edits \\
Algorithm~5 ($2$-Swap Deletions) & $O(n^2)$ & $\widetilde{O}_k(t n^{1/k})$ per deletion & $\widetilde{O}_k(t n^{1+1/k})$ aux; $8k-4$, $2$ swaps \\
Algorithm~6 (Sparse Del.\ Bursts) & $O(n^2 + sn)$ & $\widetilde{O}_k(r t n^{1/k})$ per burst & $\widetilde{O}_k(t n^{1+1/k})$ aux; $2(4k-2)(1+4mc)^{1/p}$, $s$ swaps \\
Algorithm~7 (Dense Del.\ Bursts) & $O(n^2 + s n\log n)$ & $\widetilde{O}_k(r t n^{1/k})$ per burst & $\widetilde{O}_k(t n^{1+1/k})$ aux; $8(4k-2)$, $s$ swaps ($5s \ge 9b$) \\
Single Del.\ Burst (Thm.~\ref{thm:part3-bursts}(1)) & $O(n^2)$ & $\widetilde{O}_k(r t n^{1/k} + st)$ & $\widetilde{O}_k(t n^{1+1/k})$ aux; $(4k-2)(1+b/(s+1))$, $s$ swaps \\
\bottomrule
\end{tabularx}
\caption{Baseline polynomial-time (§\ref{sec:baseline-poly}) versus upgraded sublinear worst-case time (§\ref{sec:sublinear-metric}) in a finite metric space $(V, d)$ with $n = |V|$. Here $t = t_{\mathrm{MSF}}$ is the per-edge dynamic MSF oracle time ($t = \widetilde{O}(1)$ amortized~\cite{HdLT01} or randomized adaptive worst-case~\cite{MPGY26}; $t = n^{o(1)}$ deterministic worst-case~\cite{CGLNPS20,NSW17}), $k \ge 2$ is any fixed integer, $r \le b$ is the burst size, and $E = n g^2 \cdot \mathbf{1}_{\{1/u \ge \sqrt{n}/g^2\}}$ ($g = t\log^{O(1)} n$, absorbed into $\widetilde{O}(t\sqrt{n}/\varepsilon)$ whenever $t = \widetilde{O}(1)$).}
\label{tab:time-space}
\end{table}

\subsection{Baseline Polynomial-Time and Linear-Auxiliary-Space Analysis}
\label{sec:baseline-poly}

Because every maintained tree $T$ in Algorithms~1--7 (including all dead vertices and subdivisions) is supported on distinct points of $V$, we always have $|V(T)| \le n$ and $|E(T)| \le n - 1$. A single elementary observation answers all cheapest-crossing-pair queries across cuts of $T$ in $O(n^2)$ time without scanning all $\binom{n}{2}$ pairs per cut.

\begin{lemma}[{\bf MST Cut-Reduction}]
\label{lem:mst-cut-reduction}
Let $X \subseteq V$ be any nonempty subset and let $F = \operatorname{MST}(X)$ be a minimum spanning tree of $(X, d)$ under the fixed tie-breaking total order. For any spanning tree $T$ with $X \subseteq V(T)$ and any edge $e \in E(T)$ whose removal partitions $V(T)$ into $(C_1, C_2)$ with both $C_1 \cap X$ and $C_2 \cap X$ nonempty, the unique minimum-weight pair in $(C_1 \cap X) \times (C_2 \cap X)$ is attained by an edge of $F$ crossing $(C_1, C_2)$. Consequently, after computing $F$ via Prim's algorithm in $O(|X|^2) \le O(n^2)$ time and $O(n)$ auxiliary space:
\begin{enumerate}
    \item For any single cut $T \setminus \{e\}$, the cheapest crossing pair in $X \times X$ is found in $O(n)$ worst-case time.
    \item Simultaneously across all $|E(T)| < n$ cuts of $T$, the cheapest crossing pair in $X \times X$ for every edge of $T$ is found in $O(n^2)$ worst-case time.
\end{enumerate}
\end{lemma}

\begin{proof}
Let $f^* = (u, v)$ be the minimum-weight pair crossing $(C_1 \cap X, C_2 \cap X)$ under the fixed tie-breaking order. The unique $u$--$v$ path in $F$ must contain at least one edge $e' \in E(F)$ crossing $(C_1, C_2)$. By the cycle property of minimum spanning trees, $d(e') \le d(f^*)$ in the tie-breaking order, while cut minimality yields $d(f^*) \le d(e')$, so $e' = f^*$. Given $F$ (which has $|X| - 1 < n$ edges), for any single cut $T \setminus \{e\}$ we label $C_1$ and $C_2$ by a depth-first search on $T$ in $O(n)$ time and scan $E(F)$ in $O(n)$ time to find the minimum crossing edge. Repeating this over all $|E(T)| < n$ edges of $T$ takes $O(n^2)$ total time and $O(n)$ auxiliary space.
\end{proof}

\begin{theorem}[{\bf Baseline Polynomial Time and Linear Auxiliary Space of Algorithms~1--7}]
\label{thm:time-space-baseline}
In any finite metric space $(V, d)$ of size $n = |V|$ with $O(1)$-time distance access, Algorithms~1--7 as written use $O(n)$ auxiliary space ($O(n^2)$ total space if the metric is stored explicitly), and achieve the deterministic worst-case computation times listed in Column~2 of Table~\ref{tab:time-space} (with $O(|A_0|^2) \le O(n^2)$ initialization for Deletions-Only).
\end{theorem}

\begin{proof}
Storing the persistent tree $T$, its projection $R$, vertex flags, and temporary MSTs uses $O(n)$ auxiliary space throughout.

\emph{Fully-Dynamic (Algorithm~1 and Theorem~\ref{thm:part1-frontier}):} In Algorithm~1, an insertion scans $V(T)$ in $O(n)$ time and a deletion prunes dead leaves in $O(n)$ time. Each of the $s = O(\varepsilon^{-2}\ln(2/\varepsilon))$ scored slots runs in $O(n^2)$ worst-case time: (i)~live and arbitrary-pair exchanges use Lemma~\ref{lem:mst-cut-reduction}(2) with $X = A$ and $X = V(T)$ in $O(n^2)$ total time; (ii)~for redirection, sorting $E(T)$ and sweeping threshold $z$ upward with union-find records for each oriented edge $e = vw$ the largest $z \le \ell_e$ where $v$'s quotient node is empty of degree $\le k$ in $O(n\log n)$ time, after which one $O(n)$ traversal of the $v$-side of $T \setminus \{vw\}$ per oriented edge checks $d(r, w) \le k^6 \ell_e$ in $O(n^2)$ total time; and (iii)~compression scans all maximal subdivision paths (segments) of lengths summing to $< n$, evaluating both scores in $O(\sum L^2) = O(n^2)$ time. In Step~3 (Kruskal output correction on a copy of $T$), computing $F = \operatorname{MST}(A)$ takes $O(n^2)$ time, contracting edges $< B$ takes $O(n)$ time, and by Lemma~\ref{lem:mst-cut-reduction} scanning sorted edges of $F$ with union-find takes $O(n\log n)$ time. Total time is $O(s\, n^2) = O(\varepsilon^{-2}\ln(2/\varepsilon)\, n^2)$ per update. For Primal Core with Extension Lock (Theorem~\ref{thm:part1-frontier}), each of the $s$ swaps takes $O(n^2)$ time by Lemma~\ref{lem:mst-cut-reduction}(2) with $X = V(T)$, giving $O(s\, n^2)$ time per update.

\emph{Insertions-Only and Bursts (Algorithms~2 and~3):} In Algorithm~2, batch attachment takes $O(rn)$ time and $s$ swaps take $O(s\, n^2)$ time by Lemma~\ref{lem:mst-cut-reduction}(2) with $X = A$, totaling $O(rn + s\, n^2)$ time per batch. In Algorithm~3, maintaining the priority queue $Q$ uses $O(n)$ auxiliary space; greedy attachment and heap insertions take $O(bn)$ time per burst, and each of $\le \lfloor s/2 \rfloor$ promotions takes $O(n^2)$ time for one Primal Core swap in $T_{\mathrm{core}}$, giving $O(bn + s\, n^2)$ time per burst.

\emph{Deletions-Only and Bursts (Algorithms~4--7 and Theorem~\ref{thm:part3-bursts}(1)):} Initializing from $\operatorname{MST}(A_0)$ takes $O(|A_0|^2) \le O(n^2)$ time and creates $< n$ singleton lists. Because Extension Lock only discards or concatenates lists and swaps replace lists by singletons, the total number of entries across all lists never exceeds $|A_0| - 1 < n$, keeping auxiliary space $O(n)$. During a single deletion or deletion burst, $A$ stays fixed across all slots, so computing $F = \operatorname{MST}(A)$ \emph{once} in $O(n^2)$ time answers every cheapest-live-cut query in $O(n)$ time by Lemma~\ref{lem:mst-cut-reduction}(1). Sorting and sweeping the $< n$ abstract entries with union-find takes $O(n\log n)$ per slot in Algorithms~4 and~7 (yielding $O(n^2 + \varepsilon^{-1} n\log n)$ and $O(n^2 + s n\log n)$), while scanning lists takes $O(n)$ per slot in Algorithms~5 and~6 (yielding $O(n^2)$ and $O(n^2 + sn)$). Single-burst cutoff reconnection (Theorem~\ref{thm:part3-bursts}(1)) takes $O(n^2)$ time.
\end{proof}

\subsection{Upgrading to Sublinear Worst-Case Time in Finite Metric Spaces}
\label{sec:sublinear-metric}

We now upgrade the $O_\varepsilon(n^2)$ baseline of Section~\ref{sec:baseline-poly} to \emph{sublinear worst-case update time} in $(V, d)$ against an adaptive adversary. Preprocessing $(V, d)$ sorts each point's distance row in $O(n^2 \log n)$ time and $O(n^2)$ space, with fixed total orders for tie-breaking.

\vspace{2mm}
\noindent\textbf{Modular Dynamic MSF Oracle Interface.}
We parameterize dynamic Minimum Spanning Forest maintenance on sparse auxiliary graphs $H$ over $V$ by a black-box comparison-based oracle $\mathcal{M}$ supporting: (i)~\texttt{Init}$(n, r)$ on an empty-edge graph configured for up to $r$ elementary edge edits in setup time $I_{\mathrm{setup}}(n, r)$; (ii)~\texttt{InsertEdge}$(u, v, \omega)$ and \texttt{DeleteEdge}$(u, v)$ in per-edge time $T_{\mathrm{MSF}}(n)$, reporting the exact MSF edge exchange in $O(1)$ time; and (iii)~\texttt{Weight}$()$ in $O(1)$ time and \texttt{PathMax}$(u, v)$ in $O(\log n)$ time (via a top-tree updated on each MSF exchange). Define $t = t_{\mathrm{MSF}} := 1 + T_{\mathrm{MSF}}(n) + I_{\mathrm{setup}}(n, r)/r$. Standard instantiations yield $t = O(\log^4 n) = \widetilde{O}(1)$ deterministic amortized~\cite{HdLT01}, $t = \widetilde{O}(1)$ randomized adaptive worst-case~\cite{MPGY26} (storing incident edge-ID XORs on persistent link-cut trees for $O(1)$ exchange reporting and initializing on a dummy $\lceil\sqrt{r}\rceil$-clique plus an $n$-star of weight $+\infty$), and $t = n^{o(1)}$ strictly deterministic worst-case~\cite{CGLNPS20,NSW17}.

\begin{lemma}[{\bf Periodic MSF Space-Rebuilding}]
\label{lem:periodic-msf-m}
Suppose $\mathcal{M}$ uses space $O((m_0 + r)\cdot g(n))$ over $r$ elementary edits ($g(n) = t\log^{O(1)} n$) with $I_{\mathrm{setup}}(n, r) = O(r T_{\mathrm{MSF}}(n))$. For any dynamic auxiliary graph $H$ whose edge count never exceeds $M_H$, $\operatorname{MSF}(H)$ can be maintained in $O(t)$ worst-case time per elementary edit and $O(M_H \cdot g(n))$ space unconditionally over an unbounded update sequence.
\end{lemma}

\begin{proof}
Set epoch length $r = M_H$ elementary edits and maintain two instances $\mathcal{M}_{\mathrm{act}}$ and $\mathcal{M}_{\mathrm{bg}}$ plus a static edge-table $E_{\mathrm{cur}}$ of size $\le M_H$. At each epoch start, snapshot $E_{\mathrm{snap}} = E_{\mathrm{cur}}$ and initialize $\mathcal{M}_{\mathrm{bg}}$ via \texttt{Init}$(n, 3M_H)$. On each of the next $r$ edits, update $\mathcal{M}_{\mathrm{act}}$, log the edit in a FIFO queue $Q$, and advance $\mathcal{M}_{\mathrm{bg}}$ by $\le 3$ elementary operations (inserting from $E_{\mathrm{snap}}$, then draining two logged edits from $Q$). After $r$ edits, $\mathcal{M}_{\mathrm{bg}}$ matches $H$ after at most $2M_H$ edits; promote $\mathcal{M}_{\mathrm{bg}}$ to $\mathcal{M}_{\mathrm{act}}$ and reclaim the old instance. Every live instance processes at most $3M_H$ edits, capping space at $O(M_H \cdot g(n))$ and worst-case time at $O(t)$.
\end{proof}

\vspace{2mm}
\noindent\textbf{Four-Forest Rotating Metric Certificate and Strict $O(n^2)$ Space Switch.}
Given $u \in (0, 1)$, let $B_{\mathrm{blk}} = \lceil\sqrt{n}\rceil$, $K_L = \min\{n, \lceil\sqrt{n}/u\rceil\}$, and let $S \subseteq V$ be a deterministic greedy hitting set of size $p_G = \widetilde{O}(n/K_L) = \widetilde{O}(u\sqrt{n})$ hitting every vertex's $K_L$-nearest-neighbor ball. Following~\cite{GHMY26}, let $H = J_A \cup K_S$ consist of the radial list graph $J_A$ (connecting consecutive live terminals in the sorted distance list of each center $z \in V$ for terminals whose $K_L$-ball contains $z$ or with $z \in S$) and the representative clique $K_S$ on $O(p_G/u + B_{\mathrm{blk}}) = \widetilde{O}(\sqrt{n})$ representatives obtained from an Euler-tour partition of a trimmed snapshot MST. To eliminate~\cite{GHMY26}'s $\Omega(n/\varepsilon^2)$ worst-case rebuild spikes and $O_\varepsilon(n^2)$ space blowup:
\begin{enumerate}
    \item \emph{Four-Forest Rotation:} Widen the snapshot MST heavy-edge trim to $2B_{\mathrm{blk}} + p_G$ edges (guaranteeing trimmed snapshot weight $W_{\mathrm{snap}} \le 8\operatorname{OPT}(A)$ across two epochs by~\cite[Lemma~5.1]{GHMY26}) and rotate four instances of $H$ in epochs of $B_{\mathrm{blk}}$ updates (\emph{serving}, \emph{retiring}, \emph{building} at $\widetilde{O}(t\sqrt{n}/u)$ work per update, and \emph{replaying} at double speed).
    \item \emph{Strict $O(n^2)$ Space Switch ($E$-Term):} When $1/u < \sqrt{n}/g^2$, $H$ has $M_H = \widetilde{O}(n K_L + (n/K_L)^2) = \widetilde{O}(n^2/g^2)$ edges, so Lemma~\ref{lem:periodic-msf-m} uses $O(M_H \cdot g) = o(n^2)$ MSF space. When $1/u \ge \sqrt{n}/g^2$, partition $V$ into $\lceil n/b_{\mathrm{blk}}\rceil$ static blocks of size $b_{\mathrm{blk}} = \lceil g^2\rceil$ and maintain the exact Kruskal forest of live terminals in each block pair $(V_i, V_j)$; their union $H_{\mathrm{blk}}$ has $O(n^2/g^2)$ edges (preserving $o(n^2)$ MSF space), preserves $\operatorname{MST}(A)$ exactly, and updates in $\widetilde{O}(n g^2)$ worst-case time. This defines the switch surcharge $E := n g^2 \cdot \mathbf{1}_{\{1/u \ge \sqrt{n}/g^2\}}$, which vanishes for $1/u < \sqrt{n}/g^2$ and is absorbed into $\widetilde{O}(t\sqrt{n}/\varepsilon)$ whenever $t = \widetilde{O}(1)$.
\end{enumerate}

To run Algorithm~1 over the rotating certificate $H$ in $\widetilde{O}(t\sqrt{n}/\varepsilon + E)$ worst-case time without blowing up the $\varepsilon$-dependence, we introduce three metric-space data structures.

\begin{lemma}[{\bf Joint Integral Repair Across Sparse Metric Certificates}]
\label{lem:joint-integral-m}
Set $u = \varepsilon/10^5$, $K = 1+u$, $K' = K(1 + u/16)$, $W_H = w(\operatorname{MSF}(H_f))$, and $B = u W_H / 4 \in [uM/4, uM]$. For $x \in (0, B]$, let $T_x, L_x, t_x$ be as in Section~\ref{sec:part1}, $I = \int_0^B L_x\,dx$, and $H_B(A) = \int_B^\infty N_{\operatorname{MSF}(H_f)}(x)\,dx$. Then
\[
\int_0^B (t_x - 1)\,dx + H_B(A) \;\le\; 2K'M + 2I + p_G K' \tau,
\]
where $\tau = u^2 M / (2 p_G)$, so $p_G K' \tau \le u M$.
\end{lemma}

\begin{proof}
Let $U_x \subseteq A$ be the continuously live terminals across the scale-$x$ suffix ($U_x$ is nondecreasing and $L_x$ is nonincreasing in $x$). By the widened trim $2B_{\mathrm{blk}} + p_G$, whenever $L_x \le p_G$ and $x > K'\tau$, the serving snapshot satisfies $W_{\mathrm{snap}} \le 8M$ and the representative clique connects every pair in $U_x$ at distance $< x/K'$ below $x$. Along an optimal doubled Steiner tour $P$ ($w(P) \le 2M$), define for each $v \in A$ its short-range radial offset $a_v(x)$ (contributing $\le p_G$ total debits where strict $K_L$-balls miss cyclic tour neighbors at scale $x/K'$) and long-range offset $b_v(x)$ (vanishing whenever $x > K'\tau$ and $L_x \le p_G$). Switching from $a_v(x)$ to $b_v(x)$ at the single threshold $x_0 = \inf\{x > 0 : x > K'\tau \text{ and } L_x \le p_G\}$ (and setting $c_v(x) = 0$ for $x > B$) yields a monotone nonincreasing offset $c_v(x)$ on $[0, \infty)$. Integrating the quiet-certificate separation over $(0, B]$ and adding $H_B(A)$ cancels intermediate offsets and gives $\int_0^B (t_x - 1)\,dx + H_B(A) \le \int_0^\infty N_P(x/K')\,dx + 2I + p_G K'\tau \le 2K'M + 2I + p_G K'\tau$.
\end{proof}

\begin{lemma}[{\bf Local Redirection Top-Tree}]
\label{lem:local-redirection-m}
On the compressed persistent tree $T$ of Algorithm~1 (with segment maximum for bottleneck and segment sum for travel), a balanced top-tree of height $\ell = O(\log n)$ maintains a redirection index in $\widetilde{O}(\log(1/\varepsilon))$ worst-case time per tree edit that returns in $O(1)$ time a valid redirection $(v, w, r, q)$ with $d(r, w) \le k^6 \ell_{vw}$, guaranteed to find score $\ge x$ whenever $T$ has an empty quotient node of degree $\le \lfloor k/2 \rfloor$ at scale $x$ whose ordinary occupied child holds a live vertex within stored path length $k^6 x / 2$ of its port.
\end{lemma}

\begin{proof}
Assign each dead vertex $\deg_T(u) - 2$ tokens and each live vertex $k$ tokens on one incident record. From each top-tree cluster boundary, maintain cumulative token counts as a step function of bottleneck distance; merging across a join vertex $v$ transfers distributions via max with the intervening bottleneck and sums them, so before reaching any boundary, $2 + (\text{tokens})$ equals the exact empty degree unless a live vertex is hit (pushing count $\ge k$). After each merge, round cumulative counts down to powers of $1 + 1/(10\ell)$ and truncate at the first boundary distance or first key with estimated count $> 3k/4$. Over $\ell$ levels, underestimation is $< (1 + 1/(10\ell))^\ell < e^{1/10} < 1.11$, retaining every scale of true empty degree $\le k/2$ while certifying every returned scale is empty of degree $< k$.

At each join forgetting $v$, for every retained scale $q$, propagate a witness-search request of travel budget $3k^6 q / 4$, testing internal live marks and subtracting segment-sum travel toward each cluster boundary. Partition normalized residuals (remaining budget divided by $3k^6 q / 4$) into buckets of width $1/(20\ell)$, keeping only the largest-$q$ request per bucket. Across $\ell$ levels, bucket rounding loses at most $1/20$ in normalized slack, so any witness within travel $0.6 k^6 q$ succeeds with positive residual. Only $O(\log n)$ merges change per tree edit, each handling $O(\ell \log k) = \widetilde{O}(\log(1/\varepsilon))$ buckets. Preferring compression on ties ensures light segment sides have length $\le 16q$, so redirecting the first heavy edge $vw$ on a non-witness branch satisfies $d(r, w) \le k^6 \ell_{vw}$, while any ordinary-child witness of Lemma~\ref{lem:part1-start} lies within $[16(k+1) + k + k^6/2]x < 0.6 k^6 x$ of its tested join, preserving Theorem~\ref{thm:part1-main} with ordinary cutoff $\lfloor k/2\rfloor$ (adding $< u$ to the final ratio).
\end{proof}

\begin{lemma}[{\bf Asymmetric Euler-Tour Birth Index}]
\label{lem:asymmetric-birth-m}
Let $s_2 = \lceil 100/\delta\rceil = O(\varepsilon^{-2}\ln(2/\varepsilon))$, $J = \min\{n, \lceil\sqrt{n s_2}\rceil\}$, and $p_{\mathrm{birth}} = \widetilde{O}(n/J)$. A deterministic data structure using $O(nJ + n p_{\mathrm{birth}}) \le O(n^2)$ space supports every tree edit in Algorithm~1 (including bulk subtree detachment) in $\widetilde{O}(p_{\mathrm{birth}})$ worst-case time, and answers each birth query by returning $y \in V(T)$ with $d(v, y) \le 3\, d(v, V(T))$ in $\widetilde{O}(J)$ worst-case time. Across $O(s_2)$ tree edits per update, total birth-index work is $\widetilde{O}(J + s_2 p_{\mathrm{birth}}) = \widetilde{O}(\sqrt{n s_2})$ worst-case.
\end{lemma}

\begin{proof}
Maintain one permanent leaf per point $u \in V$ in a global balanced AVL sequence of the active Euler tour (segment interiors and compressed branch vertices) and an inactive AVL sequence for absent points. Testing \texttt{is\_active}$(u)$ ascends parent pointers to the active root in $O(\log n)$ worst-case time even after bulk detachments; pruning and compression simply park intervals into the inactive sequence (recycling discarded join nodes immediately so the forest has $O(n)$ nodes). Compute a deterministic hitting set $P_{\mathrm{birth}}$ of size $p_{\mathrm{birth}} = \widetilde{O}(n/J)$ hitting every $J$-nearest prefix $D_{\mathrm{birth}}(v)$, store $D_{\mathrm{birth}}(v)$ and each $v$'s nearest landmark $p(v) \in P_{\mathrm{birth}}$, and store at every internal active AVL node the argmin active vertex for each $\pi \in P_{\mathrm{birth}}$ ($\widetilde{O}(p_{\mathrm{birth}})$ time per split/join). On a birth of $v$, scan $D_{\mathrm{birth}}(v)$ with \texttt{is\_active} ($\widetilde{O}(J)$ time) and read the active root's argmin $y^*$ for $p(v)$ ($O(1)$ time), returning the closer point. If the nearest active vertex $y_{\mathrm{opt}} \notin D_{\mathrm{birth}}(v)$, then $d(v, p(v)) \le d(v, y_{\mathrm{opt}})$ and $d(v, y^*) \le d(v, p(v)) + d(p(v), y_{\mathrm{opt}}) \le 3\, d(v, y_{\mathrm{opt}})$.
\end{proof}

\begin{theorem}[{\bf Sublinear Worst-Case Time for Fully-Dynamic Metric Steiner Tree}]
\label{thm:sublinear-fd-m}
In any finite metric space $(V, d)$ of size $n = |V|$ and $0 < \varepsilon < 1$, after $\widetilde{O}(t n^2)$ preprocessing time and using strict $O(n^2)$ space (against an adaptive adversary):
\begin{enumerate}
    \item \emph{Fully-Dynamic $(2+\varepsilon)$:} Running Algorithm~1 over the rotating certificate $H$ (with depth-$4$ arbitrary-pair radial lists $H_{\mathrm{arb}}$ on $V(T)$, switching to depth $\lceil\log_2 n\rceil$ if $1/\varepsilon > n^{1/4}$, Lemmas~\ref{lem:local-redirection-m}--\ref{lem:asymmetric-birth-m}, and sorted-pair Kruskal correction over $\operatorname{MSF}(H_f)$) maintains a $(2+\varepsilon)$-competitive tree in $\widetilde{O}(t\sqrt{n}/\varepsilon + E)$ worst-case update time and $O(\varepsilon^{-2}\ln(2/\varepsilon))$ worst-case edge edits.
    \item \emph{Extension Lock $(4+\varepsilon)$:} Running Theorem~\ref{thm:part1-frontier}'s Extension Lock core over $H$ maintains a $(4+\varepsilon)$-competitive tree in $\widetilde{O}(t\sqrt{n}/\varepsilon + E)$ worst-case update time and $O(\varepsilon^{-1}\ln(2/\varepsilon))$ worst-case edits.
\end{enumerate}
\end{theorem}

\begin{proof}
If $a = 1/\varepsilon > \sqrt{n}$, maintain the exact terminal MST via the dense switch in $\widetilde{O}(nt + E) = \widetilde{O}(ta\sqrt{n} + E)$ time. For $a \le \sqrt{n}$, combining Lemma~\ref{lem:joint-integral-m}, Lemma~\ref{lem:local-redirection-m}, and the factor-$3$ birth attachment of Lemma~\ref{lem:asymmetric-birth-m} yields clipped weight $W_B \le J(1) + 12uM$ and $h_T \le 8/u$ heavy edges ($\ge B$). Sorting all $\binom{h_T+1}{2} = O(1/u^2)$ pairs of occupied components once by their $\operatorname{MSF}(H_f)$ path-maximum bottleneck and greedily linking distinct components takes $\widetilde{O}(1/\varepsilon^2) \le \widetilde{O}(\sqrt{n}/\varepsilon)$ time and yields $w(R) \le (2+25u)M < (2+\varepsilon)M$ with $O(s_2)$ worst-case edits. Updating $H$ costs $\widetilde{O}(t\sqrt{n}/\varepsilon + E)$, updating $H_{\mathrm{arb}}$ across $O(s_2)$ edits costs $\widetilde{O}(t s_2 n^{1/4})$ (or $\widetilde{O}(t s_2)$ for $a > n^{1/4}$), $s_2$ redirection queries cost $\widetilde{O}(s_2 \log(1/\varepsilon))$, and birth-index work costs $\widetilde{O}(\sqrt{n s_2})$---all bounded by $\widetilde{O}(t\sqrt{n}/\varepsilon + E)$. Space is strict $O(n^2)$ by Lemmas~\ref{lem:periodic-msf-m} and~\ref{lem:asymmetric-birth-m}. Part~(2) omits subdivisions and redirection, using $s_1 = O(\varepsilon^{-1}\ln(2/\varepsilon))$ slots.
\end{proof}

\vspace{2mm}
\noindent\textbf{Sublinear Insertions-Only via the Insertion Cap Lemma.}
For insertions-only updates (Algorithm~2), $\operatorname{OPT}(A)$ is nondecreasing, so we avoid exact nearest-neighbor queries by attaching each arrival via its cheapest incident edge in $H$ and performing $\lceil 1 + 12/\varepsilon \rceil$ discounted MSF swaps ($u = \varepsilon/12$, $K = 1+u$, $G_* = K/u$).

\begin{theorem}[{\bf Sublinear Worst-Case Time for Insertions-Only Metric Steiner Tree}]
\label{thm:sublinear-ins-m}
In any finite metric space $(V, d)$ of size $n = |V|$ and $0 < \varepsilon < 1$, using strict $O(n^2)$ space, maintaining the live certificate $H$ (list/block length $\lceil\sqrt{n}/u\rceil$, $u = \varepsilon/12$) and performing $\lceil 1 + 12/\varepsilon\rceil$ discounted $\operatorname{MSF}(H)$ swaps per arrival maintains a $(2+\varepsilon)$-competitive tree in $\widetilde{O}(t\sqrt{n}/\varepsilon + E)$ worst-case time per arrival (and $\widetilde{O}(r(t\sqrt{n}/\varepsilon + E))$ per batch of size $r$).
\end{theorem}

\begin{proof}
For each arrival $v$, let $f_v$ be its attachment length in $H$ and $a_v$ the minimum subsequent slot score. At level $z = K^j x$, count old components of the scale-$x$ suffix together with separate suffix labels only for arrivals with $f_v \ge K^j a_v$ (plus the free first terminal). Omitting an arrival with $f_v < K^j a_v$ drops its contribution only for $x \le f_v/K^j$; summing over all $j$ with $K^j a_v > f_v$ integrates per arrival to at most
\[
\sum_{j:\, K^j a_v > f_v} \frac{f_v}{K^j} \;<\; a_v \sum_{i \ge 0} K^{-i} \;=\; \frac{K}{u}\, a_v \;=\; G_* a_v,
\]
which cancels completely against the $\lceil G_* \rceil = \lceil 1 + 12/\varepsilon \rceil$ slot credits per arrival. Distinct marked labels are separated by $z/K$ in their respective quiet/arrival certificates; since $\operatorname{OPT}(A)$ is nondecreasing, applying Lemma~\ref{lem:joint-integral-m}'s short-range/long-range switch at $K^2\tau$ ($p_G \tau \le u\operatorname{OPT}(A)/8$) and summing with weights $K^{-j}$ yields $w(T) \le (2+u)K^2 \operatorname{OPT}(A) \le (2+\varepsilon)\operatorname{OPT}(A)$ in $\widetilde{O}(t\sqrt{n}/\varepsilon + E)$ worst-case time per arrival.
\end{proof}

\vspace{2mm}
\noindent\textbf{Sublinear Bursty Insertions and Deletions via the Exact Surrogate-Cut Lemma.}
For any fixed integer $k \ge 2$ and $N = n^{1/k}$, we construct a deterministic $k$-level metric bunch hierarchy~\cite{RTZ05} $V = A_0 \supseteq A_1 \supseteq \dots \supseteq A_{k-1} \supseteq A_k = \emptyset$ from the sorted distance rows in $\widetilde{O}_k(n^2)$ preprocessing time so that every $v \in V$ has a bunch $B(v)$ of size $\widetilde{O}_k(N)$ containing its nearest pivot $p_i(v) \in A_i$ at every level $i < k$. Define the fixed \emph{surrogate key}
\[
w(u, v) \;:=\; \min_{z \in B(u) \cap B(v)} 2\max\bigl\{d(u, z),\, d(v, z)\bigr\},
\]
and let $J_A^{(k)}$ be the dynamic radial list graph connecting consecutive live terminals $(u, v)$ in the sorted distance list $L(z)$ of each center $z \in V$ by key $q_z(u, v) = 2\max\{d(u, z), d(v, z)\}$. Each terminal toggle edits $\widetilde{O}_k(N)$ lists ($\widetilde{O}_k(tN)$ worst-case time), and $J_A^{(k)}$ uses $\widetilde{O}_k(t n N) = \widetilde{O}_k(t n^{1+1/k})$ auxiliary space by Lemma~\ref{lem:periodic-msf-m}.

\begin{lemma}[{\bf Direct-to-$\operatorname{OPT}$ Exact Surrogate-Cut Lemma}]
\label{lem:surrogate-cut-m}
For any fixed integer $k \ge 2$, let $C = 4k-2$ and $\beta = 2k$. Then:
\begin{enumerate}
    \item $d(u, v) \le w(u, v) \le \beta\, d(u, v)$ for all $u, v \in V$, and $w(\operatorname{MSF}(J_A^{(k)})) \le C\,\operatorname{OPT}(A)$.
    \item For every threshold $\lambda > 0$ and every live subset $A \subseteq V$, $J_A^{(k)}$ has the \emph{exact same connected components} at threshold $\lambda$ as the complete graph on $A$ weighted by $w$. Maintaining the physical edges of a tree $T$ with priority $0$ in a separate dynamic MSF union $T \cup J_A^{(k)}$ therefore exposes an \emph{exact} minimum-$w$ live crossing pair across any cut of $T$ in $O(t)$ worst-case time.
    \item Every List-of-Lengths path-invariant and threshold-counting proof of Section~\ref{sec:part3} holds verbatim with respect to $w$ without requiring the triangle inequality for $w$.
\end{enumerate}
\end{lemma}

\begin{proof}
For~(1), if two live terminals $u, v \in A$ both lie within distance $h$ of a common vertex $x$ of an optimal Steiner tree $O$ (so $d(u, v) \le 2h$), standard pivot-hopping along levels $i = 1, \dots, k-1$ yields a shared center $z \in B(u) \cap B(v)$ with $\max\{d(u, z), d(v, z)\} \le (2k-1)h$, connecting $u$ and $v$ in $L(z)$ at via-center key $\le 2(2k-1)h = (4k-2)h = C h$. A shallowest-vertex charge on $O$ integrating $\kappa_J(Ch) - 1$ over $h \in (0, \infty)$ gives $w(\operatorname{MSF}(J_A^{(k)})) \le C\,\operatorname{OPT}(A)$ (and $w(u, v) \le 2k\, d(u, v)$ directly from the bunch guarantee). For~(2), whenever $w(u, v) \le \lambda$, some shared list $L(z)$ contains $u$ and $v$ at distance $\le \lambda/2$ from $z$, so every intermediate vertex in $L(z)$ also has distance $\le \lambda/2$ from $z$, connecting $u$ and $v$ by consecutive keys $\le \lambda$; thus temporary removal of $e \in E(T)$ from the priority-$0$ union $T \cup J_A^{(k)}$ returns an exact minimum-$w$ crossing edge in $O(t)$ time. For~(3), the List-of-Lengths path invariant holds on $T = \operatorname{MSF}(J_{A_0}^{(k)})$, is preserved by Extension Lock, and is preserved by exact minimum-$w$ cut replacements because every live pair whose tree path changes crosses the replaced cut; every threshold-counting proof in Section~\ref{sec:part3} compares heavy-entry counts against $W = w(\operatorname{MSF}(J_A^{(k)}))$ using only Euler's formula and the path invariant, never invoking the triangle inequality on $w$.
\end{proof}

\begin{theorem}[{\bf Sublinear Worst-Case Time for Bursty Insertions and Deletions}]
\label{thm:sublinear-bursts-m}
In any finite metric space $(V, d)$ of size $n = |V|$ and any fixed integer $k \ge 2$ (using $\widetilde{O}_k(t n^{1+1/k})$ auxiliary space, with $C = 4k-2$, $\beta = 2k$, and $T = t n^{1/k}$):
\begin{enumerate}
    \item \emph{Bursty Insertions (Algorithm~3):} Running Algorithm~3 over $J_{\mathrm{core}}^{(k)}$ and $J_{\mathrm{all}}^{(k)}$ with half-score core marking ($K = 2$) maintains ratio $2C + \beta(5 + 4\log_3 q + 2H_q) = O(k(1 + \log(1 + b/s)))$ in $s$ swaps and $\widetilde{O}_k(r T)$ worst-case burst time (and ratio $C\frac{\lambda}{\lambda - 1}$ in $\lceil r\lambda\rceil$ swaps and $\widetilde{O}_k(rT + \lceil r\lambda\rceil t)$ time for immediate bursts $\lambda = s/b > 1$).
    \item \emph{Deletions-Only and Bursty Deletions (Algorithms~4--7 and Theorem~\ref{thm:part3-bursts}(1)):} Replacing exact metric cuts by exact minimum-$w$ cuts from $T \cup J_A^{(k)}$ (Lemma~\ref{lem:surrogate-cut-m}) and maintaining list summaries in a balanced top-tree achieves the sublinear worst-case times and ratios listed in the bottom five rows of Table~\ref{tab:time-space}, while preserving the exact worst-case recourse budgets of Section~\ref{sec:part3}.
\end{enumerate}
\end{theorem}

\begin{proof}
For~(1), by Lemma~\ref{lem:surrogate-cut-m}(1), half-score marking at $K = 2$ cancels omission with $1$ core swap per promotion and separates unlike core labels at radius $z/(2C)$, costing $2C\,\operatorname{OPT}(A)$; scaling the arc radii of Lemma~\ref{lem:clipped-attachment} to $w_v/(4\beta)$ preserves threefold decay and bounds pending weight by $\beta(5 + 4\log_3 q + 2H_q)\operatorname{OPT}(A)$ in $\widetilde{O}_k(rT)$ worst-case time. For immediate bursts $\lambda > 1$, the cap proof of Theorem~\ref{thm:sublinear-ins-m} with $K = \lambda/(\lambda - 1)$ gives $C\frac{\lambda}{\lambda - 1}$ in $\lceil r\lambda\rceil$ swaps. For~(2), Lemma~\ref{lem:surrogate-cut-m}(1)--(3) transfers Theorems~\ref{thm:part3-eps}--\ref{thm:part3-bursts} verbatim with $W = w(\operatorname{MSF}(J_A^{(k)})) \le C\,\operatorname{OPT}(A)$ in place of $2\,\operatorname{OPT}(A)$ (running Algorithm~4 with internal accuracy $\varepsilon/C$ yields $(1 + \varepsilon/(2C))W \le (C + \varepsilon/2)\operatorname{OPT}(A) < (4k-2+\varepsilon)\operatorname{OPT}(A)$). Only the $r$ deletions update $J_A^{(k)}$ ($\widetilde{O}_k(rT)$ time); each swap queries $T \cup J_A^{(k)}$ in $O(t)$ time, and maintaining exact truncated token-rank summaries (storing equal token distances with multiplicities) on a balanced top-tree handles each slot of Algorithm~4 in $\widetilde{O}_k(t + \varepsilon^{-1})$ worst-case time and Algorithms~5--7 in $\widetilde{O}(t)$ worst-case time per slot.
\end{proof}

\section{Concluding Remarks and Open Problems}

We have pushed all three dynamic Steiner tree regimes (Fully-Dynamic, Insertions-Only and Bursts, and Deletions-Only and Bursts) to the exact $(2+\varepsilon)$-competitive terminal-MST ceiling with deterministic worst-case edge recourse. Our results match the $\Omega(1/\varepsilon)$ recourse lower bound in both Insertions-Only and Deletions-Only regimes, cut Gupta--Kumar's \cite{GK14} $4$-competitive amortized fully-dynamic bound in half in the worst-case model, break the $s \ge 2b$ repeated deletion-burst threshold down to $5s \ge 9b$, establish sharp structural barriers across both persistent-tree and zero-zombie paradigms, and upgrade every regime from polynomial baseline time to sublinear worst-case update time in the finite metric-space model (Section~\ref{sec:time-space}). Three central problems remain open.
\begin{enumerate}
    \item \textbf{Near-linear $(2+\varepsilon)$ fully-dynamic recourse:} Can  $(2+\varepsilon)$-competitive fully-dynamic recourse be improved from $O(\varepsilon^{-2}\ln(2/\varepsilon))$ to $O(1/\varepsilon)$ or $O(\varepsilon^{-1}\operatorname{polylog}(1/\varepsilon))$? By Theorems~\ref{thm:bar-single}--\ref{thm:bar-zerozombie}, any such algorithm must depart from both local zombie-elimination and zero-zombie bounded-degree potential accounting. 
    \item \textbf{$1$-swap deletions and $\le 4$-swap fully-dynamic trees:} Do unrestricted adaptive policies (or maximum multiplicative stretch $\max(D/F)$) achieve $O(1)$-competitiveness with $1$ swap per deletion in the Deletions-Only regime, or $\le 4$ swaps per update in the Fully-Dynamic regime?
    \item \textbf{Repeated sparse deletion bursts ($1 \le s < 9b/5$):} Is there a history-independent competitive ratio (depending only on $b/s$) for repeated sparse deletion bursts when $1 \le s < 9b/5$, or is dependence on the number of bursts $m$ unavoidable?
\end{enumerate}

\vspace{2mm}
\noindent{\bf AI Statement.} Some of the algorithmic ideas and proofs were found by an AI system. The authors worked interactively with Gemini (Google) to improve and simplify the algorithm and proofs, and obtain some of the follow-up results. The authors take full responsibility for the contents. 


\begin{thebibliography}{99}

\bibitem{AKR95}
A.~Agrawal, P.~Klein, and R.~Ravi.
When trees collide: An approximation algorithm for the generalized Steiner problem on networks.
\emph{SIAM J. Comput.}, 24(3):440--456, 1995.

\bibitem{BC97}
P.~Berman and C.~Coulston.
On-line algorithms for Steiner tree problems.
In \emph{Proc. 29th ACM STOC}, pages 344--353, 1997.

\bibitem{BGRS10}
J.~Byrka, F.~Grandoni, T.~Rothvo{\ss}, and L.~Sanit\`a.
An improved LP-based approximation for Steiner tree.
In \emph{Proc. 42nd ACM STOC}, pages 583--592, 2010.

\bibitem{CKT99}
B.~Chandra, H.~Karloff, and C.~Tovey.
New results on the old $k$-opt algorithm for the traveling salesman problem.
\emph{SIAM J. Comput.}, 28(6):1998--2029, 1999.

\bibitem{CGLNPS20}
J.~Chuzhoy, Y.~Gao, J.~Li, D.~Nanongkai, R.~Peng, and T.~Saranurak.
A deterministic algorithm for balanced cut with applications to dynamic connectivity, flows, and beyond.
In \emph{Proc. 61st IEEE FOCS}, pages 1158--1167, 2020.

\bibitem{GHMY26}
J.~Giliberti, M.~T. Hajiaghayi, M.~Mahdavi, and X.~Yang.
A deterministic $(2+\varepsilon)$-approximation for Steiner tree under terminal updates.
arXiv:2612.39409v1, 2026.

\bibitem{GW95}
M.~X. Goemans and D.~P. Williamson.
A general approximation technique for constrained forest problems.
\emph{SIAM J. Comput.}, 24(2):296--317, 1995.

\bibitem{GGK16}
A.~Gu, A.~Gupta, and A.~Kumar.
The power of deferral: Maintaining a constant-competitive Steiner tree online.
\emph{SIAM J. Comput.}, 45(1):1--28, 2016. (Preliminary version in \emph{STOC 2013}, pages 525--534.)

\bibitem{GK14}
A.~Gupta and A.~Kumar.
Online Steiner tree with deletions.
In \emph{Proc. 25th ACM-SIAM SODA}, pages 455--467, 2014.

\bibitem{HdLT01}
J.~Holm, K.~de~Lichtenberg, and M.~Thorup.
Poly-logarithmic deterministic fully-dynamic algorithms for connectivity, minimum spanning tree, $2$-edge, and biconnectivity.
\emph{J. ACM}, 48(4):723--760, 2001.

\bibitem{IW91}
M.~Imase and B.~M. Waxman.
Dynamic Steiner tree problem.
\emph{SIAM J. Discrete Math.}, 4(3):369--384, 1991.

\bibitem{KMB81}
L.~Kou, G.~Markowsky, and L.~Berman.
A fast algorithm for Steiner trees.
\emph{Acta Informatica}, 15(2):141--145, 1981.

\bibitem{MPGY26}
S.~Meierhans, M.~Probst~Gutenberg, and Y.-C. Yeh.
Dynamic connectivity, minimum spanning tree, and $2$-edge connectivity with polylogarithmic worst-case update time.
In \emph{Proc. 67th IEEE FOCS}, 2026. (arXiv:2610.00491.)

\bibitem{MSVW12}
N.~Megow, M.~Skutella, J.~Verschae, and A.~Wiese.
The power of recourse for online MST and TSP.
In \emph{Proc. 39th ICALP}, pages 689--700, 2012.

\bibitem{NSW17}
D.~Nanongkai, T.~Saranurak, and C.~Wulff-Nilsen.
Dynamic minimum spanning forest with subpolynomial worst-case update time.
In \emph{Proc. 58th IEEE FOCS}, pages 950--961, 2017.

\bibitem{RTZ05}
L.~Roditty, M.~Thorup, and U.~Zwick.
Deterministic constructions of approximate distance oracles and spanners.
In \emph{Proc. 32nd ICALP}, pages 261--272, 2005.

\bibitem{SB14}
G.~Sharma and C.~Busch.
A note on online Steiner tree problems.
In \emph{Proc. 26th CCCG}, pages 107--112, 2014.

\bibitem{SB17}
G.~Sharma and C.~Busch.
The bursty Steiner tree problem.
\emph{Int. J. Found. Comput. Sci.}, 28(7):869--887, 2017.

\bibitem{TM80}
H.~Takahashi and A.~Matsuyama.
An approximate solution for the Steiner problem in graphs.
\emph{Math. Japonica}, 24:573--577, 1980.

\bibitem{WY95}
J.~Westbrook and D.~C.~K. Yan.
Linear bounds for on-line Steiner problems.
\emph{Inf. Process. Lett.}, 55(2):59--63, 1995.

\bibitem{XM22}
C.~Xu and B.~Moseley.
Learning-augmented algorithms for online Steiner tree.
In \emph{Proc. 36th AAAI}, pages 8744--8752, 2022.

\end{thebibliography}
\end{document}